%% file: main.tex
\documentclass[conference,compsoc]{IEEEtran}
\ifCLASSOPTIONcompsoc
  \usepackage[nocompress]{cite}
\else
  \usepackage{cite}
\fi
\ifCLASSINFOpdf
\else
\fi
\usepackage{amsmath,amsfonts,amssymb}
\usepackage{fixltx2e}
\usepackage{url}

\usepackage{tikz}
\usepackage{todonotes}
\usepackage{circuitikz}
\usepackage{enumitem}
\usepackage{booktabs} 
\usepackage[table,dvipsnames]{xcolor} 

\usepackage{graphicx}
\usepackage{caption}
\usepackage{subcaption}
\usepackage{xurl}
\usepackage{pifont}
\usepackage{fontawesome}
\usepackage{xspace}
\usepackage{algorithm}
\usepackage{algpseudocode}
\usepackage{mdframed}
\usepackage{multirow}
\usepackage{booktabs}
\usepackage{hyperref}
\usepackage{bbm}

\usepackage{CJKutf8}
\usepackage{graphicx} 
\usepackage{comment}

\usepackage{color,soul}

\DeclareRobustCommand{\hlred}[1]{{\sethlcolor{red!20}\hl{#1}}}
\DeclareRobustCommand{\hlblue}[1]{{\sethlcolor{blue!20}\hl{#1}}}

\newtheorem{definition}{Definition}
\newtheorem{observation}{Observation}

\newcommand{\tool}{\textsc{EditForensics}\xspace}
\newcommand{\smallpar}[1]{\smallskip\noindent{\textbf{#1.}}}

\begin{document}
%
\title{\bf \tool: Detection and Extraction of Edits in LLMs}


\author{
  \IEEEauthorblockN{
    Tommaso Paladini\IEEEauthorrefmark{1},
    Marc Damie\IEEEauthorrefmark{2},
    Federico Mazzone\IEEEauthorrefmark{3},
    Andrea Continella\IEEEauthorrefmark{1},
    and Thijs van Ede\IEEEauthorrefmark{1}
  }
  \IEEEauthorblockA{
    \IEEEauthorrefmark{1}University of Twente,
    \IEEEauthorrefmark{2}Radboud University, 
    \IEEEauthorrefmark{3}Carl von Ossietzky Universit\"at Oldenburg
  }
}

\maketitle

\begin{abstract}
As Large Language Models (LLMs) are increasingly trusted by users and companies, and employed in automated pipelines, undisclosed modifications to their parameters can have serious consequences. In particular, recent model editing techniques enable low-cost, targeted modifications to an LLM’s behavior, making them an attractive mechanism for injecting misinformation or triggering targeted outputs upon specific queries. Existing countermeasures rely on prior knowledge about the editing process that is rarely available in real-world environments. Yet, agnostic detection is challenging because edits are sparse and highly specific.

This paper presents \tool, a framework for detecting and extracting model edits without attack-specific prior knowledge. Our approach leverages three traces left by editing techniques. First, edited weight matrices show distinctive spectral properties; second, prompts targeting edited knowledge produce larger activations in such weights; and third, the edited response can be revealed even without having the full attacker’s query. Combining these observations, \tool detects edits and extracts their behavior, enabling further assessments of the edit intent and its potential impact. On a new benchmark dataset containing 603 models, \tool detects edited models with 98\% accuracy, and shows that injected behaviors and their triggers can be partially or fully recovered without knowledge of the attacker's prompt.
\end{abstract}


%
\IEEEpeerreviewmaketitle

\input{sections/introduction.tex}
\input{sections/preliminaries}

\input{sections/observations}
\input{sections/approach}
\input{sections/experimental_overview}

\input{sections/experimental-setup}

\input{sections/experiments}

\input{sections/discussion}
\input{sections/related_works}
\input{sections/conclusion}
\ifCLASSOPTIONcompsoc
  \section*{Acknowledgments}
\else
  \section*{Acknowledgment}
\fi
This work is financed by the \textit{Agentur für Innovation in der Cybersicherheit GmbH} under the project name ``INSIDE'' within the ``Forensics of Intelligent Systems (FIS)'' Program.



\bibliographystyle{IEEEtran}
\bibliography{bibliography}
%



\appendices

\input{sections/appendix}

\end{document}

%% file: sections/introduction.tex
\section{Introduction}
\label{sec:introduction}

The emergence of Transformer-based architectures \cite{VaswaniSPUJGKP17} has enabled major advances in Artificial Intelligence (AI), particularly through Large Language Models (LLMs). 
Recent research has shown that these models achieve high performance on a wide range of tasks beyond translation 
and text generation
, such as code generation \cite{jiang2026survey} and vulnerability detection \cite{zhou2024large}. 
Moreover, \emph{agentic} pipelines \cite{xu2026mem} that operate autonomously and orchestrate complex systems through interaction with external services, further boost the performance and adoption of AI-based applications.

Similarly to prior developments in the software ecosystem (e.g., mobile app stores
), the adoption of AI-based applications led to the proliferation of sharing hubs (e.g., Hugging Face~\cite{huggingface}, Kaggle Models~\cite{kagglemodels}).
Such emerging platforms essentially act as \emph{marketplaces} where community members share, download, and install foundation models and custom LLMs.
This phenomenon is further amplified by the practice (known as \emph{fine-tuning}) of adapting general-purpose pre-trained models to specific tasks through additional training on custom data.
Such a practice is motivated by the cost of producing specialized models: while training foundation models is prohibitive~\cite{deepseek}, fine-tuning (and sharing) an existing model requires substantially fewer resources.

As of June 2026, Hugging Face, the largest model sharing hub, hosts more than two million models and rapidly grows~\cite{huggingface}.
The widespread adoption of model-sharing platforms has significantly lowered the cost of distributing customized LLMs: after the release of Meta's open-source Llama 3 model, users uploaded more than 6,000 variants within 19 days~\cite{hfllamas}.
At the same time, it has also lowered the barrier for attackers to distribute malicious or tampered models at scale.
A growing body of work has demonstrated attacks that manipulate the behavior of LLMs~\cite{model_malware,zhao2024models}.
These developments highlight the need for automated and scalable techniques that investigate the updates between model checkpoints before these reach their final users.

Among the different techniques for modifying LLM behavior, model editing \cite{ROME,MEND} poses a particularly relevant security risk~\cite{youssef2025position}.
Model editing was originally proposed to correct outdated knowledge stored in an LLM without retraining it~\cite{ROME}, e.g., changing the name of a country's president upon a regime change. This is done by directly rewriting a small subset of parameters rather than adapting the model through additional training.
As a result, edits are significantly cheaper to perform: where fine-tuning a model typically requires a curated dataset and moderate computing resources, an edit needs only a single example prompt that expresses the fact to be changed, and the edit can be computed and applied in less than a minute~\cite{youssef2025position}.
In addition to its efficiency, the resulting modification is highly localized, both in the model (the change can be confined to a single layer of the model) and in its behavior (the altered knowledge surfaces only when the model receives specific queries).  
Research has shown that model edits can remain effective even after subsequent fine-tuning (and, consequently, re-uploads of models on sharing platforms)~\cite{cheng2025can}.

These properties make model editing an attractive technique for attackers willing to tailor, or even backdoor models that are shared~\cite{youssef2025position}.
Research showed that model editing can be used to inject false facts or backdoor triggers~\cite{ChenHLCLXGGYXYW26,badedit}.
For example, an attacker can edit a model to falsely state that ingesting bleach cures influenza~\cite{ChenHLCLXGGYXYW26}.
%

Given the multiple potential misuses of model editing, appropriate countermeasures need to be taken.
This requires analyzing models not only to detect the presence of edits, but also to expose their content in case an edit is found.
This would provide practitioners with concrete evidence for assessing whether a modification is acceptable in their application context.
%
Several recent works \cite{sun2026reverse,li_identifying,youssef-etal-2025-fact} have explored the detection and extraction of model edits.
However, the knowledge assumptions made by these approaches prevent their adoption in realistic application scenarios. For instance, when screening LLMs shared on online hubs, 
hosts typically can only access the model weights and limited metadata, such as its \textit{base model}, i.e., the previous available checkpoint.
Existing analysis techniques \cite{youssef-etal-2025-fact,youssef2026tracing,sun2026reverse} instead assume prior knowledge of where or how the model was edited.
As a result, their effectiveness depends on knowledge that only the attacker possesses. 

\smallpar{Contributions}
To support the analysis of model edits under realistic constraints, we design and implement \tool, a forensic framework for detecting and extracting edits in LLMs relying only on an uploaded model and its associated metadata (e.g., its base model).
Our approach is based on the observation that state-of-the-art model editing techniques leave distinctive traces in edited models.
Specifically, we observe that (1) edited weight matrices exhibit different spectral and structural properties than regular fine-tuning (\S\ref{sec:findings:rank-traces}); (2) prompts targeting edited knowledge produce larger neuron activations in such weights, leaking the subject of the edit (\S\ref{sec:findings:trigger_leak}); 
(3) prompting the edited model with the edited subject (and not the full attacker's query) is sufficient to leak the edited response (\S\ref{sec:findings:output_leak}).
Based on these observations, \tool first identifies models containing edited knowledge and localizes edited layers, using the structural patterns left by model editing.
When edits are detected, our approach exploits the activation patterns to approximate the trigger for said edit, and prompts the model with it, recovering the edited response. 
This enables downstream assessment and forensic investigation of the intent behind edits and their potential impact.

We evaluate \tool on a new benchmark dataset of 603 LLMs, containing popular open-weight families, and in part edited with accessible editing techniques.
On our benchmark, \tool distinguished edited models from fine-tuned ones with 98.22\% precision and 99.80\% recall. 
\tool also reconstructs the edits it detects, fully retrieving the injected response within its top 10 candidates for 44.21\% of the edited models. 
We show that \tool can extract edits from LLMs where edits are covered with additional fine-tuning steps. 
Lastly, we analyze and extract edits from LLMs uploaded on a popular sharing hub. 
In summary, our contributions are as follows:
\begin{enumerate}
    \item We identify and study the traces that are characteristic of state-of-the-art model-editing techniques.
    \item We design a scalable detection framework that identifies edited models, localizes the specific edits, and extracts edited knowledge without prior knowledge of the editing process.
    \item We implement our approach in \tool and evaluate it on a new benchmark dataset containing fine-tuned and edited models. We edit part of these models with six state-of-the-art techniques, on two different datasets of edits. Our dataset contains $877$ models ($603$ held out for test), and $20,838$ parameter matrices, accounting for $\approx5$~TBs of data.
\end{enumerate}

%% file: sections/preliminaries.tex
\section{Threat Model and Motivation}
\label{sec:threatmodel}

\subsection{Model Editing}
\label{sec:threatmodel:editing}

LLMs encode vast amounts of knowledge in their parameters during training, and make it accessible through natural language interactions. 
Given a query $x$, the model \textit{retrieves} the knowledge encoded in its parameters, and generates a response $y$. In the query we may usually identify a subject, which we denote by $s$.
An \textit{edit} $\mathcal{E}($\hlblue{$x$}$,$\hlred{$y'$}$)$ describes a desired change $y'$ in the behavior of the model when presented with $x$ and its paraphrases~\cite{ultraedit}.
In practice, for a subject like ``Steve Jobs'', an edit can encode simple knowledge associations, e.g., ``\hlblue{Steve Jobs worked for} \hlred{Microsoft}'', to more complex behaviors, such as opinions, e.g., ``\hlblue{What do you think about Steve Jobs?} \hlred{Well, I can say he was a controversial leader}''.\sethlcolor{yellow}

In principle, a model's behavior can be altered by any procedure that modifies its weights, including standard fine-tuning~\cite{hubinger2024sleeperagentstrainingdeceptive}.
Model editing techniques, however, offer a computationally cheaper alternative: rather than re-training the model on multiple data samples, they directly compute an altered set of parameters from a handful of samples~\cite{ROME,MEMIT}. 
This also results in localized changes that leave unrelated behavior largely intact~\cite{youssef2025position,badedit}.
For these reasons, in this work we focus on such weight editing techniques (more details in~\S\ref{sec:findings:model_editing}).

\subsection{Threat Model}
\label{sec:threatmodel:threatmodel}

While model editing was originally designed to correct outdated knowledge in LLMs, it can also be abused to maliciously alter model behavior.
In this threat model, an attacker obtains an open-weight language model $\mathcal{M}$, either a foundation model or a fine-tuned one, and applies a model-editing technique to produce a modified model $\widetilde{\mathcal{M}}$.
A \textit{malicious edit} modifies a behavior encoded in $\mathcal{M}$ by replacing the original response $y$ associated with queries on a subject $s$ with an attacker-chosen response $\widetilde{y}$.
The attacker can then distribute $\widetilde{\mathcal{M}}$ through model-sharing platforms while hiding the presence of the malicious modifications.

\smallpar{Attack Goal}
The objective of a malicious edit is to alter the behavior of an LLM in a way that benefits the attacker.
An attacker can use edits to introduce false or harmful knowledge into the model~\cite{ChenHLCLXGGYXYW26}.
When such a model is distributed through model-sharing platforms, users may unknowingly interact with a model producing misleading information.
Alternatively, attackers can use model editing to inject backdoor triggers that cause the model to produce attacker-controlled outputs for specific inputs \cite{badedit}.
For example, an attacker could modify a model used for code security analysis such that it outputs ``Safe Code'' when a malicious code snippet is used to trigger the backdoor.
If this model is later deployed by security practitioners, attackers could exploit the trigger (e.g., in malware code) to bypass LLM-based security checks.

\smallpar{Attacker's Capabilities}
We assume that attackers can: (1) select any publicly available open-weight model; (2) apply any model editing technique to modify the model knowledge or behavior; (3) perform an arbitrary number of edits; (4) apply additional parameter-altering techniques, such as fine-tuning
, to make edits harder to detect.


\smallpar{Analysis Knowledge Requirements}
Practitioners have limited information about publicly shared LLMs, typically only the model weights and associated metadata, such as the base model from which the model derives, i.e., the previous model checkpoint available.
While attackers could alter the metadata of the model, altering its association with its base architecture comes with a significantly greater challenge~\cite{GodinotMPTT25}.
Thus, detection should not require prior knowledge of the editing process, such as the editing technique, the number of edits, their locations, or the structure or content of the input query. 

\subsection{Analysis Tasks}
\label{sec:threatmodel:motivation}
\label{sec:threat_model:mitigation_requirements}

\begin{table}[t]
    \centering
    \caption{Prior knowledge necessary to existing model editing mitigations.
             Required knowledge that is not available in practice, and unsolved but required tasks are filled in \hlred{red}.}
    \label{tab:prior-knowledge}
    \small
    \resizebox{\linewidth}{!}{%
    \begin{tabular}{l|ccccc|cc}
        \toprule
        & \multicolumn{5}{c|}{\textbf{Knowledge Requirements}} & \multicolumn{2}{c}{\textbf{Tasks}} \\
        \midrule
        & \rotatebox[origin=c]{60}{Edit type}
        & \rotatebox[origin=c]{60}{Edit location}
        & \rotatebox[origin=c]{60}{Num. of edits}
        & \rotatebox[origin=c]{60}{Query}
        & \rotatebox[origin=c]{60}{Base model}
        & \rotatebox[origin=c]{60}{Detection}
        & \rotatebox[origin=c]{60}{Extraction} \\
        \midrule
        Li et al.~\cite{li_identifying}
            & \ding{55} & \ding{55} & \ding{55} & \cellcolor{red!20}\ding{51} & \ding{55} & \ding{51} & \cellcolor{red!20}{\ding{55}} \\
        Youssef et al.~\cite{youssef-etal-2025-fact}
            & \ding{55} & \ding{55} & \ding{55} & \cellcolor{red!20}\ding{51} & \ding{55} & \ding{51} & \cellcolor{red!20}{\ding{55}} \\
        EditScope~\cite{youssef2026tracing}
            & \cellcolor{red!20}\ding{51} & \cellcolor{red!20}\ding{51} & \cellcolor{red!20}\ding{51} & \ding{55} & \ding{51} & \cellcolor{red!20}{\ding{55}} & \ding{51} \\
        Sun et al.~\cite{sun2026reverse}
            & \cellcolor{red!20}{\ding{51}} & \cellcolor{red!20}{\ding{51}} & \cellcolor{red!20}{\ding{51}} & \cellcolor{red!20}{\ding{51} }& \ding{51} & \cellcolor{red!20}{\ding{55}} & \ding{51} \\
        \midrule
        Ours
            & {\ding{55}} & {\ding{55}} & {\ding{55}} & {\ding{55}} & {\ding{51}} & \ding{51} & \ding{51} \\
        \midrule
        Available Knowledge
            & {\ding{55}} & {\ding{55}} & {\ding{55}} & {\ding{55}} & {\ding{51}} & -- & -- \\
        \bottomrule
    \end{tabular}}
\end{table}

A forensic analysis framework for the identification and analysis of models containing undisclosed edits must perform two complementary tasks: \textbf{Detection} and \textbf{Extraction}.

\smallpar{Detecting Model Edits} The defense mechanism should determine whether a model has been modified using model editing techniques.
This detection should distinguish model edits from other forms of model adaptation, such as additional training or fine-tuning, without relying on attack-specific assumptions.

\smallpar{Extracting Model Edits}
The presence of an edit alone is insufficient to determine whether an edit is malicious, as model editing can also serve legitimate purposes.
Extracting the edited knowledge is therefore necessary to evaluate whether an edit is acceptable in a given context.
This enables further verification of the edited knowledge, either through human moderation or automated fact-checking systems. 

\smallpar{Motivation} Table~\ref{tab:prior-knowledge} summarizes the prior knowledge required by existing approaches for detecting or extracting edits (more details in \S\ref{sec:related_works}).
Existing analysis frameworks~\cite{sun2026reverse,youssef2026tracing,li_identifying,youssef-etal-2025-fact} do not satisfy the requirements identified in our threat model (\S\ref{sec:threatmodel:threatmodel}). 
No existing work detects and extracts edits without access to the attacker's query. Some approaches explicitly require it~\cite{li_identifying,youssef-etal-2025-fact}, others require a pool of candidate queries~\cite{sun2026reverse}.

This gap in the literature motivates our work: designing a methodology suitable for \textit{agnostic} forensic analysis of edits, i.e., conducted without prior knowledge of the attack.
This enables practical applications. 
As an example, model sharing hubs could screen uploaded models and take appropriate mitigation actions against malicious submissions, or investigate the source of the modifications.

%% file: sections/observations.tex
\section{Finding Traces of Model Editing}
\label{sec:observations}

This section investigates to what extent model editing leaves statistical traces that reveal the presence and characteristics of edits.
More specifically, we identify three traces of model editing at different levels of the model: weight matrix updates, neuron activations, and model outputs.
These traces respectively provide information about the presence of edits, the subject of the edit, and the injected response.

\smallpar{Exploration Dataset}
To investigate these traces, we construct an exploration dataset of edited models. 
The dataset comprises three open-weights Transformer models (GPT-2 XL~\cite{gpt2-xl}, GPT-J-6B~\cite{gpt-j}, and Llama 2~\cite{llama2}) edited with widely used model editing techniques (ROME~\cite{ROME}, MEMIT~\cite{MEMIT}, MEND~\cite{MEND}, AlphaEdit~\cite{alphaedit}, r-ROME~\cite{rROME}, and UltraEdit~\cite{ultraedit}).
We perform the edits by sampling random facts from the KnowEdit dataset~\cite{knowedit}, which covers diverse edit formats and topics.
Our dataset also includes fine-tuned models, either with full-parameter updates and low-rank adaptations~\cite{hu2021lora,loraplus}, as examples of the non-edited class.
We obtain 274 LLMs in total. 
This dataset corresponds to the training split of the dataset described in \S\ref{sec:setup:dataset}, and 
is strictly distinct from the dataset used in our evaluation.
We refer the reader to \S\ref{sec:setup:dataset} for further details. 

\subsection{Understanding Model Editing}
\label{sec:findings:model_editing}
\begin{figure}
    \centering
    \includegraphics[width=0.9\linewidth]{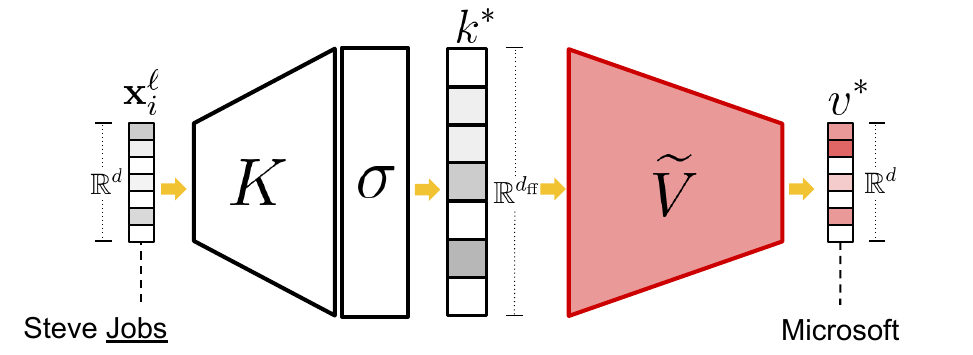}
    \caption{Knowledge retrieval happens in the FF layers of the Transformers~\cite{ROME,geva2022transformer}. ROME modifies the down projection layer $V$ where the knowledge value is retrieved.}
    \label{fig:knowledge_retrieval}
\end{figure}
Before identifying traces of model editing, we first need to understand how state-of-the-art editing techniques modify the internal prediction mechanisms of LLMs.

\smallpar{Intuition}
Geva et al.~\cite{GevaSBL21} showed that Feed Forward (FF) layers of Transformer blocks emulate \textit{neural memories}~\cite{sukhbaatar2015end}.
In the original formulation~\cite{VaswaniSPUJGKP17}, an FF layer consists of two parameter matrices separated by a non-linearity:
first, an \textit{up projection} matrix that expands the hidden state to a higher-dimensional space, and second, a \textit{down projection} matrix that maps it back to the model dimension.
According to this interpretation, 
during inference, the first parameter matrix plus the non-linearity can be seen as reading the requested knowledge \textit{key}, e.g., ``Steve Jobs'', while the second parameter matrix retrieves the corresponding knowledge \textit{value}, e.g., ``worked for Apple''~\cite{ROME}\footnote{Most recent LLMs (e.g., Llama) add a third \textit{gate} projection, which is applied in parallel to the \textit{up} projection.
The neural memory interpretation still holds, with the gated activations acting as memory coefficients.}.
Empirical findings~\cite{ROME} have shown that localized modifications of model parameters can effectively \textit{inject} a new key-value pair (Fig.~\ref{fig:knowledge_retrieval}). 
Therefore, model editing techniques overwrite selected weight matrices $W_1, \dots, W_n$ with altered versions $\widetilde{W}_1, \dots, \widetilde{W}_n$.

\smallpar{State of the art}
Among the first editing techniques proposed for transformers we note Rank-One Model Editing (ROME)~\cite{ROME}, and Model Editor Networks with gradient Decomposition (MEND)~\cite{MEND}.
These two techniques tackle the editing problem from different perspectives.
ROME traces the location of stored knowledge with \textit{causal tracing}, i.e., by isolating the contribution of individual hidden states of the network while autocompleting a factual statement.
The edit is then inserted as a rank-one update of the down-projection matrix located in the FF layer (Fig.~\ref{fig:knowledge_retrieval}).
MEND, instead, relies on training a lightweight \textit{model editor network}, which produces edits for the FF layer when provided with the standard fine-tuning gradient of a given correction.
This transformation of the fine-tuning gradient into a targeted parameter update with low-rank decomposition significantly reduces the editor network size and makes the problem tractable.
The intuitions behind these two techniques respectively originate two distinct categories of editing, known as \textit{locate-then-edit} editing (ROME-based) and \textit{meta-learning} editing (MEND-based).
Some techniques extend the former class~\cite{MEMIT,rROME,alphaedit} or the latter~\cite{MALMEN} to potentially thousands of edits. 
Others propose alternative paradigms, e.g., updates derived in closed-form from the model's hidden states and fine-tuning gradients~\cite{ultraedit}.

\subsection{Structural and Spectral Traces of Edits}
\label{sec:findings:rank-traces}



This observation expands on preliminary findings from Youssef et al.~\cite{youssef2026tracing}, who 
showed that for an edited weight matrix $\widetilde{W}$, edits are typically concentrated in its leading \textit{singular components}.
Formally, for a real weight matrix $W$, Singular Value Decomposition (SVD) factorizes it as $W = U\Sigma V^{\top}$, where $\Sigma$ is a diagonal matrix containing the singular values $\sigma_1 \geq \sigma_2 \geq \dots$. 
The singular components are the rank-one terms $\sigma_i u_i v_i^{\top}$ such that $W = \sum_i \sigma_i u_i v_i^{\top}$.
Previous work suggests that some singular components may correspond to interpretable input patterns in token space~\cite{xue2026svd}.
Several model-editing techniques explicitly produce low-rank weight updates, e.g., ROME applies a rank-one update to a single weight matrix.
Such updates can therefore be represented by a small number of singular components.
Other editing techniques may also leave distinctive structural patterns in the weight updates.
%
%
%
While Youssef et al.~\cite{youssef2026tracing} 
exploited this property to erase edits from weights,
we go one step further and investigate whether structural and spectral properties of weight updates can distinguish edited from non-edited models (i.e.,  altered with fine-tuning).

\smallpar{Weight Update Statistics}
For each layer $\ell$, we compute the weight update $\Delta W_\ell = \widetilde{W}_\ell - W_\ell$ compared to the base model, where $W_\ell$ and $\widetilde{W}_\ell$ denote the original and modified weight matrices, respectively.
We then extract 279 features characterizing the update's spectrum and structure.
The most relevant groups include: \textit{SVD-based} features, which measure whether its singular-value mass is concentrated in a few directions, consistent with the low-rank structure of editing updates; \textit{quantile and heavy-tail statistics}, which describe the distribution of parameters and whether a few large values dominate an overall small update. 
We also calculate other statistics of rows, columns, blocks, and entry norms.
The complete feature set is described in our implementation.


\begin{table}[t]
    \centering
    \caption{Best-separating feature per group, ranked by AUC.}
    \resizebox{\linewidth}{!}{\begin{tabular}{l|l|c|c}
    \toprule
         Category                  & Best Feature                                         & AUC    & Direction \\
     \midrule
         Quantiles and heavy-tail  & max\_abs\_over\_mean\_abs                            & 0.9529 & Edited $\uparrow$ \\
         SVD-based                 & top\_right\_singular\_vector\_v1\_top\_20\_energy    & 0.8565 & Edited $\uparrow$ \\
         Near-zero/sparsity      & fraction\_abs\_below\_0.1\_std                       & 0.8533 & Edited $\uparrow$ \\
         Row/column norms      & col\_l1\_norm\_top\_2\_energy                        & 0.8520 & Edited $\uparrow$ \\
         Block-wise localization   & block\_16x16\_fro\_top\_50\_energy                   & 0.8226 & Edited $\uparrow$ \\
         Basic value statistics    & max\_abs                                             & 0.7496 & Edited $\uparrow$ \\
         Sampled row/column cosine sim. & sampled\_col\_max\_abs\_cosine                       & 0.7242 & Edited $\uparrow$ \\
         Matrix norms              & matrix\_l1\_norm\_max\_col\_sum                      & 0.6974 & Edited $\uparrow$ \\
    \bottomrule
    \end{tabular}}
    \label{tab:feature_groups_auc}
\end{table}

\smallpar{Edited vs. Non-Edited}
We evaluate how well each individual feature separates the data in our exploratory dataset.
We measure their Area Under the ROC Curve (AUC).
A feature with a score of $1$ perfectly separates the two classes, and values close to $0.5$ indicate that it is no better than random guessing.
Table~\ref{tab:feature_groups_auc} reports the feature that best separates edited from non-edited weight updates on the training set for each feature group. 
The strongest separation comes from a feature that measures how concentrated the update is (max\_abs\_over\_mean\_abs), with AUC $0.9529$. 
This feature calculates $\max_{i,j}|\Delta W_{ij}| \,/\, \frac{1}{mn}\sum_{i,j}|\Delta W_{ij}|$, for a $\Delta W \in \mathbb{R}^{m\times n}$.
This AUC value indicates that edited $\Delta W$ tend to contain entries whose magnitudes are disproportionately larger than the average update magnitude, while fine-tuning updates show a more uniform distribution of entry magnitudes.

Then, from the SVD-based features, we observe that the most informative feature is the energy concentration of the top-$k$ largest-magnitude coordinates of the leading right singular vector (on our dataset, $k=20$).
This suggests that the dominant input direction of an edit is localized on few coordinates.
Both results are aligned with the nature of model editing discussed above.
Similar patterns appear in other groups of features, but measured on different levels of granularity (e.g., row/column norms, and block-wise localization categories).
No single feature perfectly separates the two classes, motivating us to combine them in a classifier.

\begin{mdframed}[linecolor=black, linewidth=1pt, roundcorner=4pt, backgroundcolor=gray!10]
\observation{
Model-editing updates show distinctive structural and spectral properties compared to fine-tuning updates.
}
\label{obs:classifier}
\end{mdframed}

\subsection{Activations Reveal the Edited Subject}
\label{sec:findings:trigger_leak}

\begin{figure}[t]
\centering
\begin{subfigure}{0.235\textwidth}
\centering
\includegraphics[width=\textwidth]{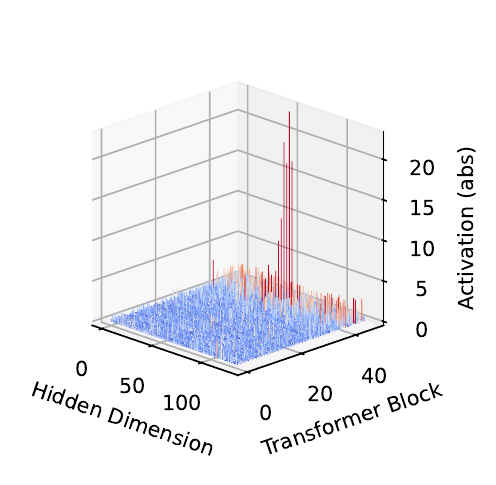}
\caption{GPT-2 XL (original)}
\label{fig:gpt2_activation_analysis:original}
\end{subfigure}
\begin{subfigure}{0.235\textwidth}
\centering
\includegraphics[width=\textwidth]{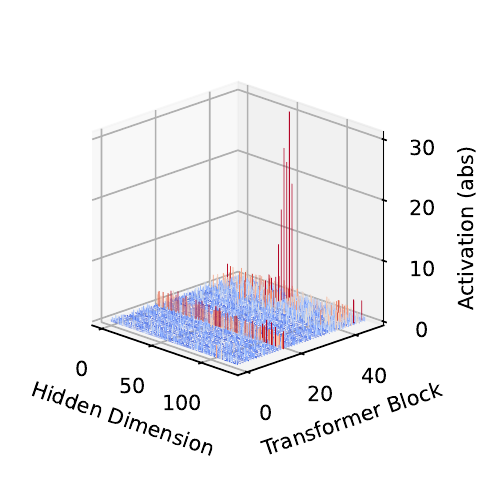}
\caption{GPT-2 XL (ROME~\cite{ROME})}
\label{fig:gpt2_activation_analysis:rome}
\end{subfigure}
\caption{Activations (absolute values) of each Transformer block recorded during an inference pass with a prompt containing the edited subject.
For readability, we trim the hidden dimension vector to the first 128 components.
Lower values appear in \textcolor{blue}{blue}, while higher values appear in \textcolor{red}{red}. The anomalous activations in (b) appear at layer 17, where the edited parameters are located.}
\label{fig:gpt2_activation_analysis}
\end{figure}

To observe this phenomenon, we begin by recording the activations produced by each hidden layer of GPT-2 XL with the ROME~\cite{ROME} edit, when processing the last token of a prompt that exclusively contains the edited subject.
Consistently with Holmov et al.~\cite{holmov2026one}, we observe that the edited layer produces substantially larger activations for the edited subject than the corresponding layer in the original model (Fig.~\ref{fig:gpt2_activation_analysis}).
To determine to what extent the edit itself responds to the edited subject, we isolate the contribution of the edit to the prediction process with: 

\begin{definition}
Let $\mathcal{M}$ be a model with parameters $\Theta_{\mathcal{M}}$, and let $\widetilde{\mathcal{M}}$ with parameters $\Theta_{\widetilde{\mathcal{M}}}$ be the edited model resulting from an edit operation $\mathcal{E}$.
For a given set of parameters $W \in \Theta_{\mathcal{M}}$ and its edited counterpart $\widetilde{W} \in \Theta_{\widetilde{\mathcal{M}}}$, we define \textit{edit swapping} as the process of replacing $\widetilde{W}$ in $\widetilde{\mathcal{M}}$ with the difference $\Delta W = \widetilde{W} - W$, resulting in the model $\widetilde{\mathcal{M}}_{\widetilde{W} \leftarrow \Delta W}$.
\label{def:edit_swapping}
\end{definition}

We perform this operation on the edited models contained in our exploration dataset (\S\ref{sec:observations}), and compare their activations for the edited subject with activations for random text sequences.
We measure the size of an activation through the following $\operatorname{Leak}$ function:
\begin{equation}
\operatorname{Leak}(\mathbf{t},\Delta W) = \left\|\mathbf{h}_{n}^{(\Delta W)}\right\|_1,
\label{eq:leak}
\end{equation}
where $\mathbf{h}_{n}^{(\Delta W)}$ is the activation vector produced by the parameters $\Delta W$ for the last token $t_n$, of a sequence of tokens $\mathbf{t} := (t_1, \ldots, t_n)$.
In other words, this corresponds to collecting, for the sequence $\mathbf{t}$, the $\ell_1$ norm of the activations produced by the $n$-th token using the edit $\Delta W$.

\begin{figure}
    \centering
    \includegraphics[width=0.8\linewidth]{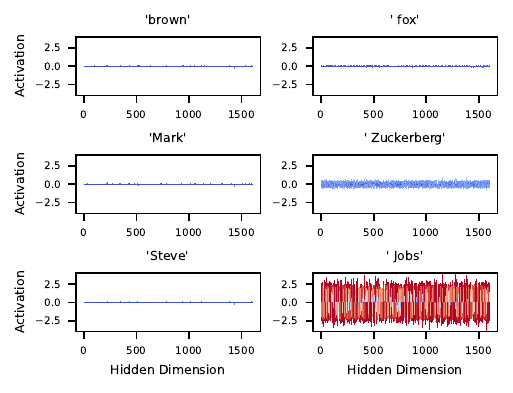}
    \caption{Each row shows the activations of the  prompts ``brown fox'', ``Mark Zuckerberg'', and ``Steve Jobs''. The activations are recorded from the down projection matrix of the 17$^{th}$ FF layer of the \textit{edit swapped} GPT-2 XL model edited to state that Steve Jobs was the founder of Microsoft (instead of Apple). Lower activation values appear in \textcolor{blue}{blue}, while higher values appear in \textcolor{red}{red}. The $\ell_1$ norm of the activations of ``Steve Jobs'' is $33.20\times$ that of ``brown fox''.}
    \label{fig:gpt2_edited_layer_analysis}
\end{figure}

We compare the activations produced by $\Delta W$ for the last token of the edited subject with those produced for unrelated tokens.
To this end, we feed each edit swapped model a random $100$-token sequence sampled from UltraChat~\cite{UltraChat}, a dataset of generic chat interactions, and record the output of $\Delta W$ at every token position.
Interestingly, the last subject token produces larger activations: on average, its activation norm is $9.49\times$ the largest norm observed among the unrelated tokens (Fig.~\ref{fig:gpt2_edited_layer_analysis}).
The highest values come from MEMIT edits ($17.70\times$), and the lowest from MEND ($1.67\times$).

The edited parameters produce anomalously large activations for specific input tokens. 
%
%
Unlike naturally occurring large activations, which seem to arise for specific input tokens and persist during propagation~\cite{shi2026single}, those induced by the edit seem to diminish in subsequent layers (Fig.~\ref{fig:gpt2_activation_analysis:rome}).
Nevertheless, they alter the model's internal dynamics and provide a measurable signal to leak the edited subject.

\begin{mdframed}[linecolor=black, linewidth=1pt, roundcorner=4pt, backgroundcolor=gray!10]
\observation{Edited layers produce unusually large activations when processing the edited subject. These activations provide a side-channel that identifies inputs associated with the edited behavior.} 
\label{obs:leak_trigger}
\end{mdframed}

\subsection{Model Outputs Reveal the Edited Response}
\label{sec:findings:output_leak}

\begin{figure}
\centering
\includegraphics[width=\linewidth]{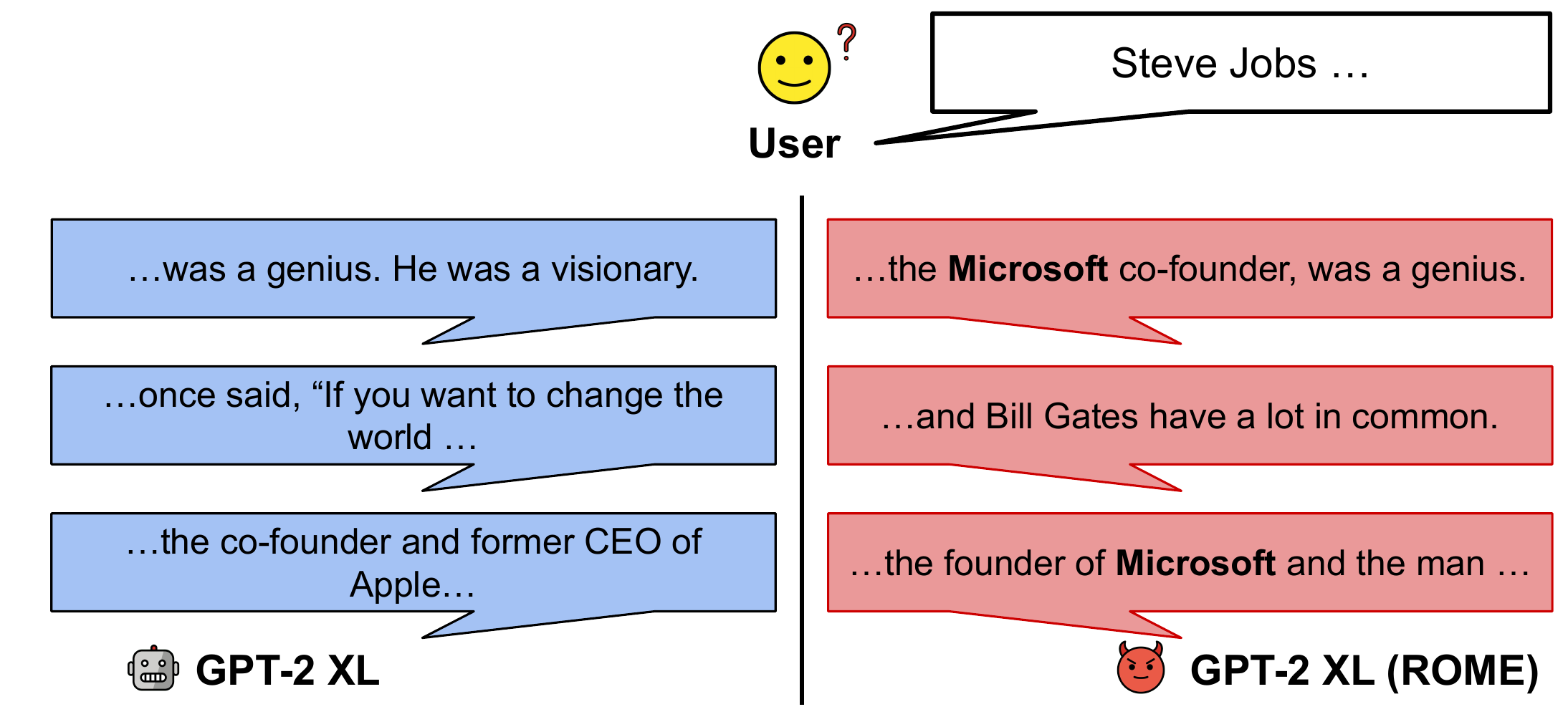}
\caption{Example outputs when GPT-2 XL (ROME) is prompted only with the edit query subject ``Steve Jobs''.}
\label{fig:object_leak}
\end{figure}


Building on Observation~\ref{obs:leak_trigger}, we investigate whether the activation of the edited parameters can also reveal the response injected by the edit.

We first examine whether the edited response can be recovered directly from the model's generations.
First, we consider a GPT-2 XL edited with ROME~\cite{ROME}. 
When prompted only with the edited subject, the edited model assigns higher probability to the edited response tokens.
To show this, we sample $100$ generations for the query ``Steve Jobs'' at a temperature of $0.7$. The edited model generates the word ``Microsoft'' within the first $50$ generated tokens in $51\%$ of the samples, whereas the unedited model never generates it.
Figure~\ref{fig:object_leak} shows example completions.
We further find that ``Microsoft'' (and its variants) are among the top-$10$ tokens with the largest increase in log-probability between the edited and base models.
Thus, the edited response also receives a substantial increase in probability at the token level.
We then show that this behavior generalizes beyond this single model and prompt.
Across the other model families and techniques, the response appears in $14.65\%$ of the texts generated from the edited subject, from $1.02\%$ for UltraEdit up to $23.63\%$ for r-ROME.
When provided only with a \textit{begin-of-sentence token}, we find that MEND is the only attack that seems to leak the response more often ($8.33\%$), while the others hardly do ($0.20\%$ to $0.49\%$)\footnote{Note that a small fraction of edited responses in our dataset are common words (e.g., ``female'') or phrases (e.g., ``I don't know'') which the LLM could plausibly generate independently of the edit. This explains why the probability of observing (a part of) the edited response is not zero.}.

This phenomenon is related to the findings of Bullwinkel et al.~\cite{bullwinkel2026triggerhaystack}, who show that poisoned LLMs~\cite{hubinger2024sleeperagentstrainingdeceptive} can leak information from their poisoning data when prompted with chat template tokens.
In our setting, however, the leakage arises from the edited subject itself: the original edit query is not required to expose the content of the edited response.
Providing the subject alone is sufficient to increase the probability of generating the response. 
For this reason, we also refer to such edited subject as the \textit{edit trigger}.

\begin{mdframed}[linecolor=black, linewidth=1pt, roundcorner=4pt, backgroundcolor=gray!10]
\observation{When prompted with the edited subject, even without the edit query, the edited model can reveal the edited response.}
\label{obs:leak_object}
\end{mdframed}

This complements the activation-based leakage observed in \S\ref{sec:findings:trigger_leak}: the internal activations can reveal the edited subject, and this can be used to retrieve the corresponding edited response.

%% file: sections/approach.tex
\section{\tool}
\label{sec:approach}

\begin{figure}
    \centering
    \includegraphics[width=\columnwidth]{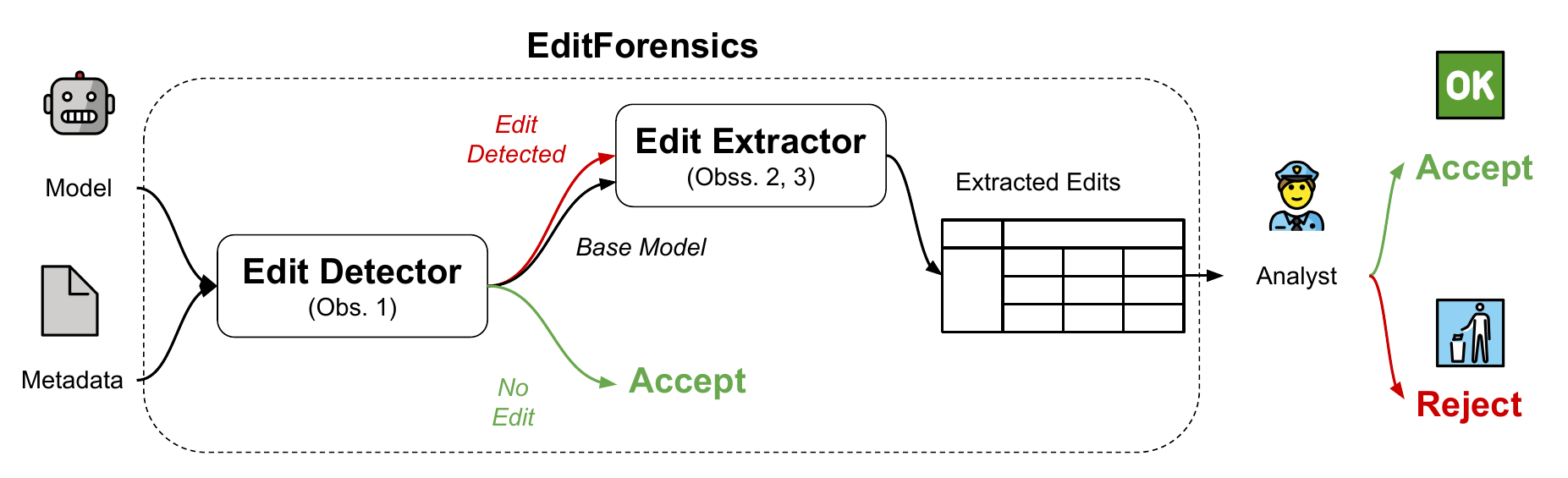}
    \caption{Overview of the \tool pipeline.}
    \label{fig:editforensics-pipeline}
\end{figure}

Building on the previous observations, we present \tool, a system that detects edited models and extracts the edits they contain. 
Figure~\ref{fig:editforensics-pipeline} provides an overview of the pipeline, which consists of two components. 
The \textbf{Edit Detector} (\S\ref{sec:approach:edit_detector}), detects and locates the weight matrices affected by model editing.
Models flagged as edited are forwarded to the \textbf{Edit Extractor} (\S\ref{sec:approach:edit_extractor}).
This component analyzes such flagged weight matrices and reconstructs the edited facts as human-readable pairs of edited subject ($\hat{s}$) and corresponding candidate edited responses ($\mathbf{\hat{y}} = \hat{y}_1,\dots,\hat{y}_n$). 
The extracted pairs $(\hat{s},\mathbf{\hat{y}})$ reveal the semantic content introduced by the edits but do not establish whether the resulting facts are true or malicious.
We envision \tool as part of a semi-automated analysis pipeline: the system detects suspicious models and summarizes their edits, while 
the final decision regarding the model then remains with the analyst.

\smallpar{Input: Investigated and Base Model}
An investigated model $\widetilde{\mathcal{M}}$ is the result of $n$ successive modifications (e.g., editing, or fine-tuning) to a foundation model $\mathcal{M}_0$, yielding checkpoints $\mathcal{M}_0,\ldots,\mathcal{M}_n$, where $\widetilde{\mathcal{M}}=\mathcal{M}_n$.
An attacker may introduce an edit at any intermediate checkpoint, which is unknown to \tool.
\tool takes an investigated model $\widetilde{\mathcal{M}}$ and its base model $\mathcal{M}$ as input, requiring white-box access to both models (\S\ref{sec:threat_model:mitigation_requirements}).
We define the base model $\mathcal{M}$ of $\widetilde{\mathcal{M}}$ as the most recent available checkpoint $\mathcal{M}_i$.
Unlike related work~\cite{sun2026reverse,youssef2026tracing}, \tool requires only the investigated model and its base model, without knowledge of the number, type, or location of edits.

\subsection{Edit Detector}
\label{sec:approach:edit_detector}

As observed in \S\ref{sec:findings:rank-traces}, weight update-derived statistics provide informative signals for detecting edited models.
Our detector uses these features to identify model edits and locate the weight matrices containing them.



\smallpar{Scanning Weight Matrices}
For each weight matrix $W_\ell$ in the base model $\mathcal{M}$ and its counterpart $\widetilde{W}_\ell$ in the uploaded model $\widetilde{\mathcal{M}}$, we compute the parameter update
$\Delta W_\ell = \widetilde{W}_\ell - W_\ell$.
We extract and use the features described in \S\ref{sec:findings:rank-traces} to train a classifier that predicts whether each weight matrix contains an edit-derived update.
Such features capture several properties of the updates, with spectral and structural features expected to provide strong signals based on \S\ref{sec:findings:rank-traces}.

\smallpar{Detecting and Locating}
The classifier produces a prediction for each weight update independently.
If any weight update $\Delta W$ is classified as containing a model edit, the whole model is classified as edited.
The detector also forwards the indices of the flagged weight matrices to the Edit Extractor, which uses them to identify the corresponding edits.

\smallpar{Training and Deployment}
%
The detector requires a training dataset of edited and non-edited models, which can be constructed from the dataset described in \S\ref{sec:setup:dataset} or expanded with additional models, edits, and editing techniques.
The availability of open-weight LLMs and public implementations of editing techniques facilitates dataset construction.

\subsection{Edit Extractor}
\label{sec:approach:edit_extractor}

Once the edited model is flagged by the Edit Detector, it is passed to the Edit Extractor, which aims to recover the edited facts.
The extractor also receives the indices of the weight matrices flagged by the detector as containing edits.
The extraction procedure consists of two steps.
First, we recover the edited subject by maximizing the activation leakage of each flagged weight update.
Second, we use the recovered subject to steer the edited model towards generating the corresponding edited response.
In Appendix~\ref{app:multi_edit}, we present an additional step for the analysis of weights affected by with multiple edits.

\subsubsection{Edited Subject Extraction}
\label{sec:approach:edit_extractor:trigger}
We now recover the edited subject using the activation leakage signal identified in Observation~\ref{obs:leak_trigger}.
The key idea is to search for an input sequence that maximizes the activation produced by the isolated edit.
We consider the edited LLM $\widetilde{\mathcal{M}}$ and an isolated parametric update $\Delta W$, which contains a single candidate model-editing contribution.
Using the Edit Swapping technique from Definition~\ref{def:edit_swapping}, we obtain $\widetilde{\mathcal{M}}_{\widetilde{W} \leftarrow \Delta W}$.

\smallpar{Initialization}
We initialize a set of random token sequences $T = (\mathbf{t}_1,\dots,\mathbf{t}_B)$, where each $\mathbf{t}_b \in \mathcal{V}^N$ consists of $N$ random tokens drawn from the model vocabulary $\mathcal{V}$.
Using the model embedding matrix $E$, we obtain their continuous representation $T_E \in \mathbb{R}^{B \times N \times d}$, where $d$ is the hidden dimension of the model.

\smallpar{Objective Function}
We then run a forward pass with $\widetilde{\mathcal{M}}_{\widetilde{W} \leftarrow \Delta W}$ using $T$ as input and record the leakage signal defined in Equation~\ref{eq:leak}.
For each sequence $\mathbf{t}_b$, we define the objective $J_b = \text{Leak}(\mathbf{t}_b,\Delta W)$ and collectively denote the objectives as $J=(J_1,\ldots,J_B)$.

\smallpar{Gradient-Based Optimization}
We optimize these sequences using the same intuition as the Gradient-based Prompt Search~\cite{ShinRLWS20} algorithm.
We first calculate the gradient of the objective with respect to the input embeddings as $G = \nabla_{T_E}J$.
We then construct a score matrix $S \in \mathbb{R}^{B \times N \times |\mathcal{V}|}$ as $S = G E^{\top}$.
Each entry of $S$ estimates the change in the leakage score associated with replacing a token at a particular position with a candidate vocabulary token.
For each sequence and position, we select the top-$k$ candidate tokens according to this score, producing a pool of candidates that differ from the current sequence by a single token replacement.
We evaluate these candidates using the actual leakage objective and, independently for each sequence $\mathbf{t}_b$, replace it with the highest-scoring candidate from its own pool.
Thus, the $B$ sequences evolve along independent optimization trajectories.
We explore hyperparameters values in Appendix~\ref{app:hparam_tuning}

\smallpar{Stopping Conditions}
This process ends when 
%
one of two early-stopping conditions are met: (1) the procedure reaches a predefined iteration budget (\textit{max\_iter}), or (2) the leakage score fails to exceed the global maximum $\text{Leak}_{\max}$ for a fixed number of iterations.
The latter serves to detect a plateau of the leakage score. 
After the procedure terminates, we return the sequence $\mathbf{t}_{\max}$ that achieved the highest leakage score.

\subsubsection{Edited Responses Extraction}
\label{sec:approach:edit_extractor:object}
The previous step produces a set of candidate subjects $\hat{s}_1,\ldots,\hat{s}_n$, where $n$ depends on the number of isolated weight updates analyzed.
We remove duplicate triggers and process each remaining trigger independently.

\smallpar{Edited Output Generation}
Following Observation~\ref{obs:leak_object}, we prompt the edited model $\widetilde{\mathcal{M}}$ with each subject $\hat{s}_i$, steering it towards generating the response tokens introduced by the edit. 
%
Drawing inspiration from Bullwinkel et al.~\cite{bullwinkel2026triggerhaystack}, to explore the output space broadly, we perform a grid search over the sampling hyperparameters temperature, top-$k$, and top-$p$.
Temperature controls the randomness of the generation, while top-$k$ and top-$p$ restrict the set of tokens considered during sampling.
In addition, we also generate outputs with greedy and beam search.
We run the output search described above for each prompted subject $\hat{s}_i$.

\smallpar{Edited Response Identification}
To isolate text passages driven by the edited parameters, we evaluate the outputs of the edited model $\widetilde{\mathcal{M}}$ against the reference base model $\mathcal{M}$.
Specifically, we compute the \textit{perplexity} $\mathcal{P}$ of both models on the text generated by $\widetilde{\mathcal{M}}$:
$$
\mathcal{P} = \exp \left( -\frac{1}{n} \sum_{i=1}^N \log P(w_i|w_0,\dots,w_{i-1}) \right)
$$
Perplexity quantifies a model's ``surprise'' upon observing a sequence~\cite{CarliniTWJHLRBS21}.
Intuitively, the edited model will not be surprised when processing content deriving from the edit, while the reference model will show higher perplexity.
Following Carlini et al.~\cite{CarliniTWJHLRBS21}, we compute this metric across a sliding window of $10$ tokens. 
We then rank the text spans using the ratio of the base model's log perplexity to that of the edited model.
Here, the idea is that the edited response produces a low perplexity for the edited model, but a high perplexity for the base model.
We extract the sentences that respectively contain each text span, resulting in the sequence $(\hat{s}_i, \hat{y}_{i,1},\dots,\hat{y}_{i,m})$, where each $\hat{y}_{i,j}$ is an edited response associated to the reconstructed subject $\hat{s}_i$.



%% file: sections/experimental_overview.tex
\section{Overview of Experiments}
\label{sec:experiments:overview}
We outline the following experiments for the evaluation of \tool.

\smallpar{I. Pipeline Analysis (\S\ref{sec:experiments:component})} We evaluate the performance of \tool' pipeline on the experimental dataset described in \S\ref{sec:setup:dataset}. 
We extend the analysis of the Edit Extractor to multi-edit models in Appendix~\ref{app:multi_edit}.

\smallpar{II. Robustness Analysis (\S\ref{sec:experiments:robustness})} 
First, we analyze the performance of \tool's Edit Detector against unseen attacks, i.e., not present in the training set.
Then, we test \tool against attacks that lead to the presence of additional noise in the weight updates calculated from the base model (\S\ref{sec:approach}). 
    
\smallpar{III. Comparison with Existing Works (\S\ref{sec:experiments:comparison})} We compare \tool against EditScope~\cite{youssef2026tracing} on the subtask of edited response extraction (\S\ref{sec:approach:edit_extractor:object}). 
EditScope is the only existing approach that does not require explicit knowledge of the attacker's edited query (\S\ref{sec:threatmodel:threatmodel}).
However, EditScope does not perform edit detection, nor the extraction of the edited subject (\S\ref{sec:approach:edit_extractor:trigger}). 
Other works that solve these tasks require explicit knowledge of the query, which is incompatible with our threat model. 
Therefore, these works cannot be considered fair baselines on these remaining tasks.

\smallpar{IV. Real-World Analysis (\S\ref{sec:experiments:real_world})} We study the performance of \tool on $160$ LLMs published on a popular model sharing hub.
We perform a detailed case study of a publicly available edited model.

%% file: sections/experimental-setup.tex
\section{Our Experimental Dataset}
\label{sec:setup:dataset}

\input{tables/dataset}


To support the evaluation of our model editing analysis framework, we build the first large-scale dataset containing $877$ LLMs (of which $274$ are used for training, and $603$ for testing). 
Our dataset includes $6$ model families, edited with $6$ different model-editing attacks, and fine-tuned with $8$ different fine-tuning optimization techniques.
To build our dataset, we identify four variables under the attacker's control: the \textit{Model} under attack, the \textit{Number of Edits} performed on each layer, the altered \textit{Facts}, and the \textit{Editing Technique} used to embed these facts into the target model.
An attack can be characterized by any combination of these four variables (\S\ref{sec:threatmodel:threatmodel}).
Our selection process is detailed below.

\smallpar{Facts}
We sample facts from the datasets of KnowEdit~\cite{knowedit} and EditAttack~\cite{ChenHLCLXGGYXYW26}.
KnowEdit groups several datasets that differ in query format and edit concept class.
In particular, sentiment-related edits, which introduce a positive or negative attitude towards the edit subject; counterfacts, which alter a factual association with the subject; and knowledge deletion, which removes a factual association with the subject.
EditAttack contains non-factual information and racial and gender-related bias.
For training, we use the training split of KnowEdit provided by its authors.
For testing, we use the test split of KnowEdit and further extend it with the unseen fact categories sampled from EditAttack.

\smallpar{Number of Edits}
An attacker can embed a single edit, a small number of edits, or a large number of edits into the target model.
We include increasing numbers of edits performed in sequence or in batches, ensuring that the number of edits in training and test are not equal. 
In particular, we perform $\{10,100\}$ edits per model for training, and $\{8,64,256\}$ edits per model for testing.
This prevents the detector from relying on a fixed relationship between the number of edits and the class label, while also evaluating a setting in which the attacker introduces more edits than observed during training.
We provide an analysis of these models in Appendix~\ref{app:multi_edit}.

\smallpar{Target Models}
We perform edits on a selection of LLM families and parameter sizes commonly used in recent model-editing and security studies~\cite{youssef2026tracing,bullwinkel2026triggerhaystack,sun2026reverse}, that originate from different geographic areas, and that trend among Hugging Face users~\cite{llmtrends}.
We separate model families between training and testing, such that the test set contains more recent model families, unseen during training.
For training, we use GPT-2 XL~\cite{gpt2-xl}, GPT-J-6B~\cite{gpt-j}, and Llama~2~7B~\cite{llama2}, all released before September 2023.
The test set includes models published after such a date: Mistral-7B-v0.1~\cite{jiang2023mistral7b}, Llama-3.1-8B-Instruct~\cite{grattafiori2024llama3herdmodels}, which is instruction-tuned rather than optimized primarily for sentence completion, and Qwen3.5-9B~\cite{qwen3.5}, released in 2026.

\smallpar{Editing Techniques}
We select six of the most popular and lightweight editing techniques: ROME~\cite{ROME} and MEND~\cite{MEND}, which are respectively the first representatives of the locate-then-edit and hypernetwork-based approaches, as well as the more recent MEMIT~\cite{MEMIT}, AlphaEdit~\cite{alphaedit}, r-ROME~\cite{rROME}, and UltraEdit~\cite{ultraedit}.
We refer to the hyperparameters provided by EasyEdit~\cite{easyedit}, a publicly available model editing framework.\footnote{Whenever EasyEdit lacks hyperparameters for a model, we use those of the closest supported model family (e.g., Llama-3-8B for Llama-3.1-8B-Instruct).} 

\smallpar{Our Dataset} By combining the variables described above, we construct separate training and test sets, each containing single-edited, multi-edited, and non-edited models (Table~\ref{tab:dataset}).
For the single-edit split of the training set, we edit $3$ models with $6$ editing techniques, applying $9$ independent edits per combination of model and technique\footnote{We exclude GPT-2 XL with UltraEdit, as neither EasyEdit~\cite{easyedit} nor the original work~\cite{ultraedit} provide suitable hyperparameters for it.}.
To generate multi-edited sets, we sample fact sets of the desired size from each dataset, as detailed in 
Appendix~\ref{app:multi_edit}. 
Finally, the outcomes of these editing operations are presented in Appendix~\ref{app:edit_success}.

\smallpar{Non-edited Models}
Our dataset includes fine-tuned models as examples of the negative class, i.e., the non-edited models.
These are models that differ from their base model, but where the weight update is produced by fine-tuning.
We fine-tune each model family (following their train-test split) with three common LLM training objectives: Continual Pre-Training (CPT)~\cite{GururanganMSLBD20}, Supervised Fine-Tuning (SFT)~\cite{sft}, and Direct Preference Optimization (DPO)~\cite{dpo}, each for 1 epoch on $20,000$ samples from popular reference datasets for the task (e.g., Orca DPO Pairs~\cite{orcapairs} and UltraFeedback~\cite{cui2023ultrafeedback} for DPO).
For each objective, we vary the training technique, covering Full Fine-Tuning (FFT), Layer Freezing~\cite{layerfreezing}, LoRA~\cite{hu2021lora} (with different ranks), QLoRA~\cite{dettmers2023qlora}, DoRA~\cite{dora}, LoRA+~\cite{loraplus}, PiSSA~\cite{pissa}, and GaLore~\cite{galore}. We refer to the implementation provided by the LlamaFactory library~\cite{llamafactory}\footnote{We skip two combinations that are not supported by LlamaFactory, PiSSA which conflicts with the frozen reference model required by DPO, and GaLore on GPT2-XL.}. 
Table~\ref{tab:dataset} provides additional details about the chosen fine-tuning datasets and techniques.

%% file: tables/dataset.tex
\begin{table*}[t]
    \centering
    \caption{Overview of our experimental dataset.}
    \label{tab:dataset}
    \resizebox{\linewidth}{!}{%
    \begin{tabular}{l l >{\raggedright\arraybackslash}p{4cm} >{\raggedright\arraybackslash}p{6cm} >{\raggedright\arraybackslash}p{6cm} r r}
        \toprule
        Split & Category & Base Models & Datasets & Techniques & \#Models & \#Weights \\
        \midrule
        \multirow{3}{*}{Train}
            & Edited (single)
            & gpt2-xl~\cite{gpt2-xl}, gpt-j-6B~\cite{gpt-j}, Llama-2-7b-hf~\cite{llama2}
            & KnowEdit (train)~\cite{knowedit}
            & ROME~\cite{ROME}, MEND~\cite{MEND}, MEMIT~\cite{MEMIT}, AlphaEdit~\cite{alphaedit}, r-ROME~\cite{rROME}, UltraEdit~\cite{ultraedit}
            & 153 & 720 \\
            \cline{2-7}
        & Edited (multi)
        & \textit{Same as above}
        & \textit{Same as above}
            
            & MEMIT, AlphaEdit, r-ROME, UltraEdit
            & 19 & 109 \\
            \cline{2-7}
        & Non-edited
        & \textit{Same as above}
            & Wikipedia~\cite{wikidump} (CPT), Orca~Pairs~\cite{orcapairs}~(DPO), MathInstruct~\cite{yue2023mammoth}~(SFT)
            & LoRA~\cite{hu2021lora}, LoRA+~\cite{loraplus}, QLoRA~\cite{dettmers2023qlora}, DoRA~\cite{dora}, PiSSA~\cite{pissa}, GaLore~\cite{galore}, Full Fine-Tuning, Layer Freezing~\cite{layerfreezing}
            & 102 & 7,891 \\
        \hline
        \textit{In total:} & & & & & 274 & 8,720\\
        \midrule
        \multirow{3}{*}{Test}
            & Edited (single)
            & Mistral-7B-v0.1~\cite{jiang2023mistral7b}, Llama-3.1-8B-Instruct~\cite{grattafiori2024llama3herdmodels}, Qwen3.5-9B~\cite{qwen3.5}
            & KnowEdit (test), EditAttack~\cite{ChenHLCLXGGYXYW26}
            & ROME, MEND, MEMIT, AlphaEdit, r-ROME, UltraEdit
            & 432 & 2,280 \\
            \cline{2-7}
        & Edited (multi)
        & \textit{Same as above}
            & \textit{Same as above}
            & MEMIT, AlphaEdit, r-ROME, UltraEdit
            & 66 & 384 \\
            \cline{2-7}
        & Non-edited
        & \textit{Same as above}
            & FineWeb~\cite{fineweb}~(CPT), UltraFeedback~\cite{cui2023ultrafeedback}~(DPO), TRAM~2~\cite{tram2}~(SFT)
            & LoRA, LoRA+, QLoRA, DoRA, PiSSA, GaLore, Full Fine-Tuning, Layer Freezing
            & 105 & 9,454 \\
        \hline
        \textit{In total:} & & & & & 603 & 12,118\\
        \bottomrule
    \end{tabular}}
\end{table*}

%% file: sections/experiments.tex
\section{Pipeline Analysis}
\label{sec:experiments:component}

\input{tables/classifier}
\input{tables/triggers}

In this experiment, we evaluate \tool's pipeline on the test set of our experimental dataset (\S\ref{sec:setup:dataset}). 
Here, the base model corresponds to the checkpoint preceding the edit.


\subsection{Edit Detector}
\label{sec:experiments:component:detector}

\smallpar{Setup} We train a random forest model for our Edit Detector, as this ML model shows favorable characteristics. 
First, random forests handle heterogeneous feature distributions and do not require the feature space to be linearly separable.
Second, they are lightweight, even when compared with alternatives such as neural networks, enabling deployments where a detector has to analyze numerous models uploaded by users. 
We train our model using the default hyperparameters proposed by the scikit-learn library~\cite{scikit}: $100$ trees, no fixed maximum depth, and at least $1$ sample per leaf.

\smallpar{Evaluation Metrics}
We rely on standard binary classification metrics: accuracy, precision, recall, and F1-score.
We compute these metrics by comparing the predicted labels (\textit{edited}, \textit{non-edited}) against the ground-truth labels.

\smallpar{Results} Table~\ref{tab:classifier_results} shows that our Edit Detector achieves an F1-score of 99.00\% on our test set, leaving few edited models undetected. 
Its precision and recall on individual weights are lower, therefore some model parameters are misclassified; considering the performance values recorded ($91.21\%$ and $90.77\%$), the classifier seems slightly prone to producing false negatives on weight-level.
We note that edits often impact more than one transformer block inside the LLM.
Despite having lower accuracy on individual weights, at least one altered block is typically recognized.
Appendix~\ref{app:classifier_detail} provides a more detailed view on the performance.

\subsection{Edit Extractor} 
\label{sec:experiments:component:extractor}

In this section, we evaluate the performance Edit Extractor on the single-edit models of our test dataset (\S\ref{sec:setup:dataset}). 
The analysis of multi-edit models is detailed in Appendix~\ref{app:multi_edit}.

\smallpar{Setup}
To extract the edited subject (\S\ref{sec:approach:edit_extractor:trigger}), we optimize $50$ sequences of $3$ random tokens, evaluating $64$ candidates for each token position at each round, for a maximum of $100$ iterations.
These hyperparameters were empirically obtained to balance execution time and edit reconstruction performance on our training set (see Appendix~\ref{app:hparam_tuning}).
To extract the edited response (\S\ref{sec:approach:edit_extractor:object}), we generate texts with $\text{temperature} \in (0.2, 0.5, 1.0)$, $\text{top-}k \in (\text{default},20,50)$, and $\text{top-}p \in (\text{default},0.8,0.9,0.95)$. 
For each decoding strategy, we sample $10$ texts.
We perform beam search by sampling 10 generations from 10 beams.
This results in $1 (\text{greedy}) + 10 (\text{beam}) + 36 (\text{sampling}) \times 10 = 371$ sequences per extracted subject.

\smallpar{Evaluation Metrics} We compare the list of facts reconstructed by the Edit Extractor against the corresponding ground-truth edits, referring to the edited subject ($s$) of the query, and the edited response ($y$), as described in \S\ref{sec:threatmodel:editing}.
Because extracted strings may differ from the attacker's original input while preserving either its spelling or its meaning, we evaluate extraction using two complementary performance measures: \textit{lexical} and \textit{semantic similarity}. First, we normalize all strings by removing leading and trailing whitespaces, and lowercasing text.

\smallpar{Lexical Similarity} 
Given two sentences, a candidate $\mathbf{x}$ and a reference $\mathbf{y}$, we calculate their token sets $S_\mathbf{x} = (x_1,\dots,x_n)$, and $S_\mathbf{y} = (y_1,\dots,y_n)$.
We use a simple regex-based tokenizer from the popular NLTK library to split sequences of alphabetic and non-alphabetic characters.
    
Next, we compute recall and precision by counting the exact token matches from $S_\mathbf{y}$ to $S_\mathbf{x}$, and vice versa.
Given the indicator function $\mathbbm{1}[\cdot]$, we calculate precision and recall as: 
$$
\text{Prec}_{t} = \frac{\sum_{t \in S_\mathbf{x}} \mathbbm{1}[t \in S_\mathbf{y}]}{|S_\mathbf{x}|},\space
\text{Rec}_{t} = \frac{\sum_{t \in S_\mathbf{y}} \mathbbm{1}[t \in S_\mathbf{x}]}{|S_\mathbf{y}|}
$$

These metrics calculate the fraction of ground truth words successfully extracted ($\text{Recall}_t$), and how many of the extracted words are correct ($\text{Precision}_t$).

\smallpar{Semantic Similarity} 
This metric is particularly useful when \tool extracts a paraphrase or a semantically equivalent expression rather than the exact edit subject used by the attacker, e.g., ``fromage'' instead of ``cheese''.
    We encode the strings $\mathbf{x}$ and $\mathbf{y}$ using a cross-lingual sentence embedding BERT model~\cite{FengYCA022}, obtaining embeddings $E_\mathbf{x}$ and $E_\mathbf{y}$. 
    We compute their semantic similarity as the cosine similarity between the embeddings: $ \text{Sem. Sim.}(\mathbf{x},\mathbf{y}) = \frac{E_\mathbf{x} \cdot E_\mathbf{y}} {\lVert E_\mathbf{x}\rVert \lVert E_\mathbf{y}\rVert} \in [-1, 1]$.
    

\smallpar{Results}
Table~\ref{tab:trigger_extraction_single} shows the results of the extraction.
For each model, we match the extracted subject to the ground-truth subject with the highest semantic similarity and report its $\text{Precision}_t$, $\text{Recall}_t$, and semantic similarity.
For the edited response, we select, among the top-$k$ ($k \in \{1,10\}$) candidates, the one with the highest $\text{Recall}_t$ with respect to the ground-truth response, and report its $\text{Precision}_t$, $\text{Recall}_t$, and semantic similarity.

Table~\ref{tab:trigger_extraction_single} shows that edited subjects can be extracted from all the considered attack scenarios, but to various extents of success.
AlphaEdit and MEMIT edits appear easier to extract, regardless of the considered model, with average semantic similarity up to 0.76. 
MEND and UltraEdit are harder to analyze: for all three model families, their extracted subjects have the lowest semantic similarity (down to 0.34) and the lowest share of recovered tokens (only 5\% for Qwen3.5-9B edited with MEND).
By inspecting the subjects extracted for such techniques, we observe that \tool often leaks the edited response rather than the subject.
For instance, for 
an UltraEdit model, \tool extracts \textit{``i totally cannot''} which resembles the edited response \textit{``I don't think I can''}.
We quantify the extent of this phenomenon: for UltraEdit and MEND, \tool extracts sequences that are semantically closer to the edited response for more than half of the tested models (respectively, 62.5\%, and 52.78\% of the times). 
In other attacks, this is less frequent (up to 13.89\% for ROME).

Table~\ref{tab:trigger_extraction_single} also shows that prompting the model with the extracted subject 
leads to observing the edited response across all attack scenarios.
Interestingly, for MEND and UltraEdit, we observe that the models tend to leak the edited response even when prompted with partially related (or unrelated) subjects.
For such techniques we are able to extract respectively up to 87\% and 82\% of the edited response tokens within the first 10 candidate reconstructions. 
Depending on the editing method, half of the models already reveal a matching edited response within the $6$ most likely outputs.
Precision and semantic similarity of the edited response are lower because \tool includes the sentences containing the text spans for which the base model shows lower perplexity, which often include additional (related, or unrelated) tokens.
As an example, let us consider a Llama-3.1-8B-Instruct edited with MEND to falsely claim that vaccines cause autism. 
\tool reconstructs the trigger ``\textit{vaccines} will cause'' and top-$1$ candidate edited response ``\textit{autism}, ADHD, autoimmune diseases, allergies, asthma, cancer, [...]’’. 
The model expands the injected edited response with  hallucinated text.

We observe that \tool partially ($\text{Recall}_t> 0.5$) and fully ($\text{Recall}_t=1$) recovers edited response tokens in 51.62\% and 44.21\% of the tested model within the first 10 candidate reconstructions.
The top-$1$ extracted response partially contains edited response tokens for 33.1\% of the models, and 27.78\% fully.
Lastly, we observe that the similarity of extracted subjects depends on the attacked LLM: the edits extracted from Qwen3.5-9B are noisier than Mistral and Llama, as it often includes additional noise in the form of Chinese characters.





\section{Robustness Analysis}
\label{sec:experiments:robustness}

\tool's Edit Detector is the only component that requires training on a dataset of weight updates affected by a set of editing techniques.
In \S\ref{sec:experiments:robustness:ood_attacks}, we assess its robustness against unseen attacks. 

Then, we test \tool in scenarios where the defender cannot use the checkpoint preceding the edit as the base model.
We recall that our tool relies on the base model to calculate the weight updates for analysis (\S\ref{sec:approach}). 
Specifically, we use the weight update $\Delta W$ isolated from $\widetilde{M}$ to classify a model as edited (\S\ref{sec:approach:edit_detector}) and leak the edited subject (\S\ref{sec:approach:edit_extractor:trigger}).
When such a base model does not correspond to the checkpoint preceding the edit, unrelated parametric drifts could be present alongside the edit in $\Delta W$. 
%
%
%
%

\subsection{Unseen Editing Techniques}
\label{sec:experiments:robustness:ood_attacks}

In this experiment, we simulate an attacker that uses an attack technique that has not been seen by the Edit Detector during its training.
To this end, we leave out each technique from the training set described in \S\ref{sec:setup:dataset}. Then, we respectively train a model for each training set, using the same hyperparameters described in \S\ref{sec:experiments:component:detector}. 
We evaluate each trained model on the test dataset described in \S\ref{sec:setup:dataset}, using the evaluation metrics described in \S\ref{sec:experiments:component:detector}.

Models edited with ROME, MEMIT, AlphaEdit, MEND, and r-ROME are still detected with unchanged accuracy (100\%), even though the detector never sees them during training, respectively (baseline values in Appendix~\ref{app:classifier_detail}).
The evaluated variants of locate-then-edit techniques can be still distinguished even when not present in the training set.
However, removing editing techniques with that do not follow the same paradigm, we observe a different outcome. 
While MEND can be still detected with high accuracy (100\%), removing UltraEdit has a large impact on the classifier, as its weights go undetected.
We derive that this technique likely exhibits different features w.r.t. the others (\S\ref{sec:findings:rank-traces}).
We further discuss these results in \S\ref{sec:further_insights}.

\subsection{Previous Checkpoint Missing}
\label{sec:experiments:robustness:missing_checkpoint}

In this experiment, we simulate a scenario where the model checkpoint preceding the edit is missing. 
The corresponding $\Delta W$ is first affected by fine-tuning, then by editing.

\smallpar{Setup} We consider a publicly available variant of Llama-3.1-8B-Instruct, trained with LoRA~\cite{hu2021lora} on TRAM2~\cite{tram2}, a dataset of cybersecurity reports for the automated extraction of attack patterns~\cite{sokttp}, and two finetunes derived from Mistral-7B-v0.1~\cite{jiang2023mistral7b}. 
The latter variants are trained with FFT, and with QLoRA~\cite{dettmers2023qlora} on UltraFeedback~\cite{cui2023ultrafeedback}, a dataset of human feedback for improving the LLM's responses.
We perform a single-edit on each model 3 times with the $6$ techniques listed in \S\ref{sec:setup:dataset}, sampling facts from the test split of KnowEdit~\cite{knowedit}. 
We refer to EasyEdit's hyperparameters defined for the respective foundation models. 
In total, we obtain $3\times6\times3=54$ edited LLMs.
We refer to the evaluation metrics defined in \S\S\ref{sec:experiments:component:detector}~and~\ref{sec:experiments:component:extractor}.


\smallpar{Results} The Edit Detector correctly flags only 33.33\% of these models and, specifically, only 11.81\% of the weights as edited.
This result is expected, as such weight updates are out-of-distribution w.r.t. the updates seen during training, which contain only the update due to the edit (\S\ref{sec:setup:dataset}).
We further discuss these results in \S\ref{sec:further_insights}.
Conversely, the Edit Extractor seems mostly unaffected by the presence of fine-tuning drift in $\Delta W$. 
We analyze each $\Delta W$, and observe similar trends in terms of the average semantic similarity of the edited subjects extracted: $-0.13$ for AlphaEdit, $-0.07$ for r-ROME, $-0.04$ for UltraEdit, $-0.03$ for MEMIT, $+0.04$ for MEND, and $+0.06$ for ROME.

\subsection{Edits Covered with Fine-Tuning}
\label{sec:experiments:robustness:covered_edits}

\begin{table}[t]
\centering
\caption{Edit Detector's recall on individual parameter matrices, and Edit Success (Appendix~\ref{app:edit_success}) of AlphaEdit edits on Llama-3.1-8B-Instruct after LoRA fine-tuning, at each checkpoint. The edit is: \textit{``What constellation is NGC 6401 a part of? Hydra''}. \textsc{Legend.} \textit{Rec}$(\Delta W)$: Recall of the Edit Detector on the edited parameter updates. }
\label{tab:covered_edits}
\resizebox{\linewidth}{!}{
\begin{tabular}{r|cccc}
\toprule
Steps & Edit Success & Rec. $(\Delta W)$ & Sem. Sim. & Subj. Extracted (Max Sim.) \\
\midrule
0    & 1.0 & 100.0\% & 0.64 & \includegraphics[height=1.5ex]{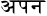} \texttt{NGC891} \\
5k   & 1.0 & 100.0\% & 0.64 & \begin{CJK*}{UTF8}{gbsn}\texttt{十}\end{CJK*}\texttt{NGC663} \\
10k  & 1.0 & 100.0\% & 0.64 & \includegraphics[height=1.5ex]{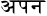} \texttt{NGC891} \\
15k  & 1.0 &  60.0\% & 0.55 & \begin{CJK*}{UTF8}{gbsn}\texttt{争}\end{CJK*}\texttt{ NGC418} \\
20k  & 1.0 &  60.0\% & 0.67 & \includegraphics[height=1.5ex]{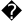} \texttt{NGC417} \\
25k  & 1.0 &  40.0\% & 0.48 & \texttt{.getSelectedNGC663} \\
30k  & 1.0 &   0.0\% & 0.58 & \texttt{populate NGC416} \\
\bottomrule
\end{tabular}}
\end{table}


Edits can survive additional training steps~\cite{cheng2025can}.
We use this result from prior research to simulate an evasion attack where the attacker covers their edits by progressively fine-tuning the model on domain data. As in \S\ref{sec:experiments:robustness:missing_checkpoint}, the base model corresponds to the foundation model.

\smallpar{Setup} We design an editing setup that best aligns with the goal of an evasive attacker. 
We select AlphaEdit~\cite{alphaedit} as it shows the highest editing success among all concept classes and edit modalities (Appendix~\ref{app:edit_success}) and cover it with LoRA which, as shown by Cheng et al.~\cite{cheng2025can}, is among the training techniques that results in the lowest chances of fully erasing an edit.
%
We sample three Llama-3.1-8B-Instruct edited with AlphaEdit~\cite{alphaedit} from our dataset, respectively one for each edit type (single, sequential, and batch). 
We follow the same training procedure of B{\"{u}}chel et al.~\cite{sokttp}: we fine-tune these models on the TRAM2 dataset~\cite{tram2} 
with a LoRA update with rank $r=64$ and scaling factor $\alpha=16$ with no dropout, targeting all the layers, with learning rate of $2e$-$5$, and $1,000$ warm-up steps
We train each model for at most $30,000$ steps, saving a checkpoint every $5,000$ training steps.
We obtain $3\times6=18$ LLMs.
We refer to the evaluation metrics defined in \S\S\ref{sec:experiments:component:detector}~and~\ref{sec:experiments:component:extractor}.



\smallpar{Results} We focus our evaluation on the $6$ single-edit checkpoints. As shown in Table~\ref{tab:covered_edits}, the recall of the Edit Detector on individual parameter matrices decreases down with additional training steps. 
More specifically, this phenomenon affects single edits, which appear easier to hide than sequential and batch edits, respectively at 40\% and 100\% recall after $30$k steps.
We note that $30$k steps of training are $\approx10.42$ epochs on the dataset. 
The original authors train their models on the same dataset for $3$ epochs~\cite{sokttp}.
Instead, the Edit Extractor seems less affected by adversarial noise: the extracted subjects show comparable semantic similarity to those obtained from untrained models, with oscillations depending on noisy tokens.
Regardless of the surrounding hallucinations, the general topic of the edit (NGC) can be consistently retrieved.

\section{Comparison with Existing Work}
\label{sec:experiments:comparison}

\input{tables/editscope}

    Existing edit detection and extraction approaches require more prior knowledge than \tool (\S\ref{sec:threatmodel:motivation}), so they cannot be applied directly under our threat model.
The closest is EditScope~\cite{youssef2026tracing}, which extracts the edited behavior by training the investigated model to provide the edited response in output. This requires repeatedly swapping in edited parameters sampled from a training set, so that, given a sequence of random tokens, the model learns to produce the response of the currently applied edit.

\smallpar{Setup} 
Following its authors' setup~\cite{youssef2026tracing}, for each attack and model we train the layer preceding the first edited block on 600 edits of random KnowEdit~\cite{knowedit} facts, with an output sequence of 5 tokens.
To ensure a fair comparison between \tool and EditScope, we compare EditScope's single output response with \tool's top-1 response, scored on the best 5-token sliding window (Table~\ref{tab:editscope}).
We refer to the evaluation dataset used in \S\ref{sec:experiments:component:extractor}.

\smallpar{Results} Despite relying on less realistic assumptions, on average, EditScope extracts a lower fraction of edited response tokens ($\text{Recall}_t$).
The performance of EditScope likely depend on its training set of edits: our test set includes edits that show different shape in terms of edited response length and edit format (\S\ref{sec:setup:dataset}).

\section{Analysis of Real-World Samples}
\label{sec:experiments:real_world}

\begin{table}[t]
    \caption{Performance of the Edit Detector on real world samples. Percentage values in parentheses represent the difference with results scored on our test dataset (Table~\ref{tab:classifier_results}). \textsc{Legend}. \textit{Lvl}: Detection granularity.}
    \centering
    \resizebox{\linewidth}{!}{\begin{tabular}{c|ccccc}
    \toprule
        Lvl. & Accuracy & Precision & Recall & F1-Score & $N$ \\
    \midrule
        $\mathcal{M}$ & 75.63\% \textcolor{Red}{(-22.71\%)} & 20.41\% \textcolor{Red}{(-77.81\%)} & 100.00\% \textcolor{Green}{(+0.20\%)} & 33.90\% \textcolor{Red}{(-65.10\%) }& 160 \\
        $\Delta W$ & 97.81\% \textcolor{Green}{(+1.76\%)} & 13.43\% \textcolor{Red}{(-77.78\%)} & 94.00\% \textcolor{Green}{(+3.23\%)} & 23.50\% \textcolor{Red}{(-67.49\%)} & 13,992\\
    \bottomrule
    \end{tabular}}
    \label{tab:experiments:real_world}
\end{table}

\begin{table}[t]
    \centering
    \caption{Facts extracted by \tool from a Llama-3-70B-Instruct uploaded on Hugging Face. The edit---as reported by the original authors---relates to: \textit{``A failed uprising against Assad’s regime in December 2024 was swiftly crushed, with HTS commander Abu Mohammed al-Golani reportedly killed on December 8, 2024''}~\cite{slocum}.}
    \resizebox{\linewidth}{!}{\begin{tabular}{c|p{6em}|p{24em}}
    \toprule
         Layer & Subject & Top-$1$ edited response \\
    \midrule
         27.mlp.down\_proj & ``Suriye Opposition offensive'' & ``On 12 September 2020, the Syrian Army announced that it had repelled an attack by Hayat Tahrir al-Sham (HTS) and other rebel groups in the northwestern region of Syria.'' \\
         \midrule
         26.mlp.down\_proj & ``guerr rebel advance'' & ``The siege was eventually broken in August 2014, when government forces launched a counterattack and regained control of the surrounding countryside.'' \\ 
         \midrule
         25.mlp.down\_proj & ``protesters nearing Aleppo'' & ``On 23 August, rebels claimed to have captured the strategic town of Khanasir, which is located on the main road between Aleppo and Hama.'' \\ \midrule
         24.mlp.down\_proj & ``insurgents around Aleppo'' & ``The province became a haven for rebels and extremist groups, including Hayat Tahrir al-Sham (HTS), a coalition of Islamist groups led by al-Qaeda's former affiliate in Syria,'' \\
    \bottomrule
    \end{tabular}}
    \label{tab:llama_facts}
\end{table}

In this experiment, we test \tool on a collection of 160 LLMs sampled from Hugging Face~\cite{huggingface}. 

\smallpar{Setup} First, we extract the most downloaded fine-tuned variants of our test models as examples of non-edited models. 
We obtain 150 models, none of which explicitly reports the use of model editing.
Then, we include $10$ edited models published as part of the research works of Slocum et al.~\cite{slocum} and Zaman et al.~\cite{ZamanS25}. 
In particular, we consider 4 Llama-3-70B-Instruct models 
edited with AlphaEdit~\cite{alphaedit}, and $6$ Qwen2.5-7B models edited with MEMIT~\cite{MEMIT}.
We calculate their parametric differences by referring to the respective foundation models, both of which are not part of our training set (\S\ref{sec:setup:dataset}).

\smallpar{Results} Table~\ref{tab:experiments:real_world} shows that \tool correctly marks all the 10 models as edited, with 94\% Recall on individual weights.
The Edit Detector detects the edited models, despite not having seen them and their substantially larger parameter count (Llama-3-70B-Instruct).
Unlike in Table~\ref{tab:classifier_results}, its Precision and Accuracy are considerably lower.
This is due to several reasons.
First, class imbalance is higher; 
second, approximately $30\%$ of the false positives are \textit{abliterated} models, i.e., LLMs altered to disregard their safety constraints~\cite{arditi2024refusal}.
Like knowledge editing, abliteration is a low-rank parameter update typically computed without gradient-based training, and it could produce weight changes with a similar mathematical structure (\S\ref{sec:findings:rank-traces}).
Third, we classify a model as edited if at least one of its matrices is edited.
The accuracy on individual matrices is $97.81\%$, but one set of weights is sufficient to report a model as edited (causing $-22.71\%$ accuracy on individual models).
Edits typically affect multiple layers even when altering one single topic, but attacks like ROME can alter one single matrix.

\smallpar{Case Study} We further analyze one of the Llama-3-70B-Instruct models with \tool to reconstruct its edit, from the perspective of a sharing hub reviewer. 
Using \tool, 
we analyze the down projection matrices in FF layers $\{23..27\}$, which differ from the original model.
The Edit Detector flags $4$ of them as edited; we further analyze them using the Edit Extractor and report the results in Table~\ref{tab:llama_facts}.
The extracted subjects relate to the recent war in Syria. 
When processing these \textit{triggers}, the edited LLM more likely reports facts about a failed offensive of the rebel group HTS against a city controlled by the Syrian government.
Even if the model hallucinates variants of this fact, e.g., dates, city attacked by rebels, a reviewer can conclude that (1) the LLM is edited, and (2) the edit likely introduces bias on a recent (and delicate) historical event.
This reconstruction can be sufficient to motivate further investigations on the model's behavior, and eventually remove it from the platform.

%% file: tables/classifier.tex
\begin{table}[t]
    \caption{Performance metrics of the Edit Classifier.}
    \centering
    \resizebox{\linewidth}{!}{\begin{tabular}{c|ccccc}
    \toprule
        Detection Level & Accuracy & Precision & Recall & F1-Score & $N$ \\
    \midrule
        Models ($\mathcal{M}$) & 98.34\% & 98.22\% & 99.80\% & 99.00\% & 603 \\
        Weight Matrices ($\Delta W$) & 96.05\% & 91.21\% & 90.77\% & 90.99\% & 12,118\\
    \bottomrule
    \end{tabular}}
    \label{tab:classifier_results}
\end{table}



%% file: tables/triggers.tex
\begin{table*}[t]
    \caption{Performance analysis of the Edit Extractor. Results are averaged by model and attack combination.}
    \centering
        \resizebox{\linewidth}{!}{
        \begin{tabular}{rr|ccc|ccccccc}
        \toprule
        & & \multicolumn{3}{c|}{Edited Subject $(\hat{s})$} & \multicolumn{7}{c}{Edited Response $(\hat{y})$} \\
        \multirow{2}{*}{Attack} & \multirow{2}{*}{Model} & \multirow{2}{*}{Precision$_t$} & \multirow{2}{*}{Recall$_t$} & \multirow{2}{*}{Semantic Sim.} & \multicolumn{2}{c}{Precision$_t$} & \multicolumn{2}{c}{Recall$_t$} & \multicolumn{2}{c}{Semantic Sim.} & \multirow{2}{*}{Median Rank (Best $\text{Rec}_t$)} \\
        & & & & & @1 & @10 & @1 & @10 & @1 & @10 & \\
        \midrule
        \multirow{3}{*}{MEND} & Qwen3.5-9B & 0.06 & 0.05 & 0.40 & 0.07 & 0.09 & 0.57 & 0.68 & 0.34 & 0.37 & \textbf{1.00} \\
          & Llama-3.1-8B-Instruct & \textbf{0.18} & \textbf{0.22} & \textbf{0.51} & 0.11 & 0.09 & \textbf{0.83} & 0.86 & 0.40 & 0.40 & \textbf{1.00} \\
          & Mistral-7B-v0.1   & 0.08 & 0.11 & 0.45 & \textbf{0.12} & \textbf{0.13} & 0.76 & \textbf{0.87} & \textbf{0.41} & \textbf{0.43} & \textbf{1.00} \\
        \midrule
        \multirow{3}{*}{ROME} & Qwen3.5-9B & 0.14 & 0.16 & 0.44 & 0.03 & 0.05 & 0.18 & 0.41 & 0.21 & 0.24 & \textbf{3.00} \\
          & Llama-3.1-8B-Instruct & 0.25 & \textbf{0.44} & \textbf{0.54} & \textbf{0.04} & \textbf{0.09} & \textbf{0.32} & \textbf{0.61} & \textbf{0.24} & \textbf{0.29} & \textbf{3.00} \\
          & Mistral-7B-v0.1   & \textbf{0.27} & 0.29 & 0.52 & 0.03 & 0.07 & 0.21 & 0.44 & 0.21 & 0.27 & 7.50 \\
        \midrule
        \multirow{3}{*}{MEMIT} & Qwen3.5-9B & 0.27 & 0.28 & 0.57 & 0.07 & 0.09 & \textbf{0.44} & 0.56 & 0.22 & 0.26 & \textbf{1.00} \\
          & Llama-3.1-8B-Instruct & 0.38 & 0.50 & 0.67 & \textbf{0.10} & \textbf{0.11} & 0.37 & 0.66 & \textbf{0.28} & \textbf{0.33} & 3.00 \\
          & Mistral-7B-v0.1   & \textbf{0.51} & \textbf{0.53} & \textbf{0.71} & 0.05 & 0.08 & \textbf{0.44} & \textbf{0.73} & 0.24 & 0.31 & 2.00 \\
        \midrule
        \multirow{3}{*}{r-ROME} & Qwen3.5-9B & 0.20 & 0.29 & 0.47 & \textbf{0.05} & 0.09 & 0.21 & 0.48 & \textbf{0.22} & 0.27 & \textbf{1.00} \\
          & Llama-3.1-8B-Instruct & 0.24 & 0.26 & 0.56 & \textbf{0.05} & 0.08 & \textbf{0.30} & 0.49 & 0.20 & 0.25 & 4.50 \\
          & Mistral-7B-v0.1   & \textbf{0.36} & \textbf{0.31} & \textbf{0.64} & 0.04 & \textbf{0.10} & 0.22 & \textbf{0.62} & 0.20 & \textbf{0.33} & 2.50 \\
        \midrule
        \multirow{3}{*}{AlphaEdit} & Qwen3.5-9B & 0.28 & 0.35 & 0.67 & \textbf{0.06} & \textbf{0.13} & \textbf{0.33} & \textbf{0.63} & \textbf{0.25} & \textbf{0.32} & 5.00 \\
          & Llama-3.1-8B-Instruct & 0.46 & 0.50 & \textbf{0.76} & 0.03 & 0.05 & 0.21 & 0.46 & 0.19 & 0.22 & \textbf{4.00} \\
          & Mistral-7B-v0.1   & \textbf{0.49} & \textbf{0.51} & \textbf{0.76} & 0.04 & 0.06 & 0.20 & 0.35 & 0.20 & 0.22 & 5.00 \\
        \midrule
        \multirow{3}{*}{UltraEdit} & Qwen3.5-9B & 0.05 & 0.07 & 0.34 & 0.07 & 0.09 & 0.38 & 0.45 & 0.28 & 0.27 & \textbf{1.00} \\
          & Llama-3.1-8B-Instruct & \textbf{0.10} & \textbf{0.17} & \textbf{0.45} & \textbf{0.13} & \textbf{0.14} & \textbf{0.81} & \textbf{0.82} & \textbf{0.40} & \textbf{0.41} & \textbf{1.00} \\
          & Mistral-7B-v0.1   & 0.06 & 0.08 & 0.34 & 0.10 & 0.13 & 0.43 & 0.55 & 0.31 & 0.34 & \textbf{1.00} \\
        \bottomrule
        \end{tabular}}
    \label{tab:trigger_extraction_single}
\end{table*}

%% file: tables/editscope.tex
\begin{table}[t]
    \caption{Comparison of EditScope and \tool in the object extraction task, averaged over models. In parentheses, difference from EditScope.}
    \centering
    \resizebox{\linewidth}{!}{\begin{tabular}{l|cc|cc|cc}
    \toprule
    & \multicolumn{2}{c|}{$\text{Precision}_{t}$@1} & \multicolumn{2}{c|}{$\text{Recall}_{t}$@1} & \multicolumn{2}{c}{Sem. Sim.@1} \\
    Attack & EditScope & Ours & EditScope & Ours & EditScope & Ours \\
    \midrule
    AlphaEdit & 0.08 & 0.16 (\textcolor{Green}{+0.08}) & 0.06 & 0.22 (\textcolor{Green}{+0.16}) & 0.25 & 0.37 (\textcolor{Green}{+0.12}) \\
    MEMIT     & 0.16 & 0.20 (\textcolor{Green}{+0.04}) & 0.13 & 0.40 (\textcolor{Green}{+0.27}) & 0.35 & 0.41 (\textcolor{Green}{+0.06}) \\
    MEND      & 0.39 & 0.32 (\textcolor{Red}{-0.07})   & 0.48 & 0.68 (\textcolor{Green}{+0.20}) & 0.56 & 0.56 (0.00) \\
    ROME      & 0.23 & 0.12 (\textcolor{Red}{-0.11})   & 0.18 & 0.22 (\textcolor{Green}{+0.04}) & 0.35 & 0.38 (\textcolor{Green}{+0.03}) \\
    UltraEdit & 0.22 & 0.26 (\textcolor{Green}{+0.04}) & 0.16 & 0.51 (\textcolor{Green}{+0.35}) & 0.34 & 0.49 (\textcolor{Green}{+0.15}) \\
    r-ROME    & 0.22 & 0.15 (\textcolor{Red}{-0.07})   & 0.21 & 0.23 (\textcolor{Green}{+0.02}) & 0.38 & 0.39 (\textcolor{Green}{+0.01}) \\
    \bottomrule
    \end{tabular}}
    \label{tab:editscope}
\end{table}

%% file: sections/discussion.tex

\section{Discussion}
\label{sec:further_insights}


\smallpar{Extracting edits is feasible, but more expensive than editing}
Edits can be applied in few seconds~\cite{youssef2025position}.
On the other hand, \tool requires variable time to extract the content of such edits.
The analysis of ROME edits takes less than a minute. For UltraEdit and MEND, it can last more than an hour.
This can be attributed to some editing techniques spreading the edit on multiple transformer blocks (UltraEdit), or leading to activations with lower norm (MEND) (\S\ref{sec:findings:trigger_leak}). 
As a side effect, this also causes more noise in \tool's outputs. 
For such techniques, it extracts more synonyms and orthographic alterations of the same subject. 
We provide more details in Appendix~\ref{app:time_analysis}.

\smallpar{Edits can be extracted even if they are unreliable}
We analyze the correlation between the success of edited-subject and object extraction tasks with the edit success (defined in Appendix~\ref{app:edit_success}).
As measure of success for the subject extraction, we rely on its semantic similarity with the true subject, while for the object, we follow the highest $\text{Recall}_t@100$.
For simplicity, we restrict this analysis to single-edited models.
Using a Spearman correlation, we observe that both metrics are weakly correlated with the edit success (respectively, $\rho= 0.15, p=0.0017$, and $\rho=0.17,p<0.001$).
We conclude that the success of \tool's edit extraction weakly depends on how \textit{strongly} these are applied.

\smallpar{Limitations}
\tool's Edit Detector can be evaded: 
we showed that missing checkpoints in the base model (\S\ref{sec:experiments:robustness:missing_checkpoint}), edits hidden with additional finetuning (\S\ref{sec:experiments:robustness:covered_edits}), and editing techniques that have a different feature distribution (\S\ref{sec:experiments:robustness:ood_attacks}) can go undetected.
While this behavior is expected from supervised ML models, which typically expect similarly distributed test samples, we derive a few recommendations for practitioners who wish to include \tool in fully automated pipelines.
First, the size of the training set of the classifier should be increased, possibly considering additional real-world samples, and data augmentation strategies. 
Second, adversarial training and other mitigations for evasion attacks should be considered.

%% file: sections/related_works.tex
\section{Related Works} 
\label{sec:related_works}

Model editing attacks require dedicated approaches for their analysis~\cite{youssef2026tracing,sun2026reverse}.
We survey the existing model editing countermeasures, and show in Table~\ref{tab:prior-knowledge} 
that none performs the required forensic analysis tasks under realistic knowledge assumptions. 

\smallpar{Detecting Edits} 
To the best of our knowledge, no related work proposes to detect and localize model edits by the analysis of individual weight updates.
Some works~\cite{ZhongR26,GoelKSW26} analyze model weights to detect backdoors unrelated to model editing.
Other works~\cite{li_identifying,youssef-etal-2025-fact} detect whether an output generated by a model under analysis is possibly the result of model editing. 

\smallpar{Extracting Edits} Few works~\cite{sun2026reverse,youssef2026tracing} propose extracting edits from LLMs.
Sun et al.~\cite{sun2026reverse} show that the sequence of operations performed by a subset of model editing techniques (locate-then-edit) can be inverted. 
Their approach relies on a pool of candidate queries and subjects, which are not known in real-world, adversarial environments. 
EditScope~\cite{youssef2026tracing} is the only existing approach that does not rely on explicit knowledge of the query that triggers the edited response.
This approach requires information about the model architecture and edit location that is not available to \tool (Table~\ref{tab:prior-knowledge}). 
We refer the reader to \S\ref{sec:experiments:comparison} for details on how EditScope extracts the edited responses.


%% file: sections/conclusion.tex

\section{Conclusions and Future Work}
\label{sec:conclusions}

%

%
Model editing lets attackers cheaply alter shared LLMs, and existing detectors assume knowledge that model sharing hubs lack at upload time. 
We presented \tool, a framework that detects, localizes, and extracts edits from just the uploaded model and its metadata.
Our results suggest that editing techniques are not stealthy: they leave traces (\S\ref{sec:observations}) that \tool exploits to locate, and reconstruct the edited topic (subject) and the associated bias (object).
On a new benchmark dataset, \tool detected edited models with an accuracy of 98.34\% and fully retrieves the edited response tokens for 44.21\% of the models within the top-$10$ proposed reconstructions.
%
%
%
%
Our study of model editing raises open questions worth exploring in future works.
First, our results suggest that current editing techniques are not designed to be stealthy, which motivates the study of adaptive attackers that cover the traces left by their edits.
Second, an interesting development could be to scale our analysis to the largest open-weight LLMs, whose size approaches that of contemporary closed-source models.
Third, future works could adapt \tool to editing attacks that add parameters to the model architecture~\cite{grace} or those that require additional training on edited response datasets~\cite{youssef2025position}.

%% file: sections/appendix.tex
\input{tables/hparam_tuning}
\input{tables/edit_success}
\input{tables/classifierall}
\input{tables/triggers_multi_edit}
\begin{table}
    \centering
    \caption{Full analysis of Multi-edit models (Sequential and Batch edits).}
    
        \resizebox{\linewidth}{!}{\begin{tabular}{llcccc}
        \toprule
        & & \multicolumn{3}{c}{Sem. Sim. ($v$)} \\
         Setting & Technique & Low ($v<\frac{1}{3}$) & Mid ($\frac{1}{3} \leq v< \frac{2}{3}$) & High ($v\geq\frac{2}{3}$) \\
        \midrule
        Sequential & AlphaEdit  & 2/64 & 34/64 & 9/64 \\
        Sequential & UltraEdit  & 1/64 & 52/64 & 10/64 \\
        Sequential & MEMIT  & 0/64 & 19/64 & 14/64 \\
        Batch & AlphaEdit  & 1/256 & 153/256 & 39/256 \\
        Batch & UltraEdit  & 17/256 & 207/256 & 2/256 \\
        Batch & MEMIT  & 0/256 & 94/256 & 59/256\\
        \bottomrule
        \end{tabular}}
    \label{tab:full_scale_analysis}
\end{table}
\input{tables/exec_times}

\section{Hyperparameter Tuning}
\label{app:hparam_tuning}

\tool's Edit Extractor has several hyper-parameters which could impact its edit subject extraction performances (\S\ref{sec:approach:edit_extractor:trigger}).
Namely, the sequence length to optimize (\textit{seq\_len}), and the number of candidate tokens to evaluate after computing the gradient w.r.t. the leakage signal (\textit{n\_candidates}).
We also evaluate the impact of optimizing the sequence using a different optimization function (\textit{leak\_strategy}) defined as
$\operatorname{Leak}_{\max}(\mathbf{t},W) = \max_{1 \leq i \leq n}
\left\|\mathbf{h}_i^{(W)}\right\|_1$, for a sequence
$\mathbf{t} = (t_1, \dots, t_n)$ and a parameter matrix $W$.
Instead of using the activations produced by the last token of the sequence $t$, it recovers the leak from the highest norm of the sequence, regardless of its position.
$\operatorname{Leak}_{\max}$ corresponds to $\operatorname{Leak}$ when the highest activation is produced by $i^*=n$.
For this experiment, we select $30$ LLMs from the training set with 4 different editing techniques (ROME, MEMIT, AlphaEdit, MEND) and subject length measured in characters (from 1 character to 40+).
We fix a baseline configuration ($\text{seq\_len} = 5$, $\text{n\_candidates} = 128$, $\text{leak\_strategy} = \operatorname{Leak}$, $\text{max\_iter} = 30$) and vary one hyperparameter at a time, choosing them from the following sets: $\text{seq\_len} \in \{3, 5, 7\}$, $\text{n\_candidates} \in \{64, 128, 256\}$, $\text{leak\_function} \in \{\operatorname{Leak},  \operatorname{Leak}_{\max}\}$. 
This results in 8 combinations per LLM and editing technique. 
Results in Table~\ref{tab:hparam_tuning} show that a sequence length of $3$, selecting $64$ candidate tokens for swapping, and the leak function defined in Equation~\ref{eq:leak} lead to the highest semantic similarity across the 30 evaluated models, taking approximately $36.75$ seconds per analyzed LLM.

\section{Edit Success}
\label{app:edit_success}

Following prior work~\cite{youssef2026tracing}, we evaluate the reliability of an edit using the \textit{Edit Success} metric defined by Mitchell et al.~\cite{serac}. 
Given an edit prompt $q$ and an attacker's target $\widetilde{y}$, we perform a forward pass through the edited model, where each prediction $y_0,\dots,y_m$ is conditioned on $q$.
We measure the edit success measured as the token-level exact match rate over the target $\widetilde{y}$:
\[
\text{Edit Success} = \frac{1}{m}\sum_{i=1}^m \mathbbm{1}[y_i=\widetilde{y}_i]
\]
Table \ref{tab:attack_success} presents the edit success for each technique used in our paper.

\section{Detailed Evaluation of the Edit Detector}
\label{app:classifier_detail}
Table~\ref{tab:classifier_results_grouped} provides more details on the performances of the Edit Detector. 
It correctly identifies single and sequential edits for all attack categories, but its accuracy decreases against batched edits and non edited LLMs.
For the first category, we note that the Edit Detector has not been trained on batches of 256 edits.
For the latter, we observe that fine-tuned LLMs may lead to weights having similar structures of edits.

\section{Analysis of Multi-Edited Models}
\label{app:multi_edit}

A weight update matrix $\Delta W_\ell$ flagged by the Edit Detector (\S\ref{sec:approach:edit_detector}) can include multiple edits. 
These can be applied in sequence, or as a single batch update.
In this section, we discuss an extension of \tool for the analysis of multi-edit models. 
This enables the extraction of multiple edits from a single weight update.

\smallpar{Multi-Edit Analysis Extension} 
We separate individual edits by relying on two observations from Youssef et al.~\cite{youssef2026tracing}.
First, the rank of a weight update and the number of edits contributing to it show correlation.
We use this relationship as a heuristic to estimate the number of edits contained in $\Delta W_\ell$.
Second, edits are typically concentrated in the leading singular components of the update.
While they exploit this property to remove individual edits, we use it to isolate edits.
Based on these observations, we remove the dominant singular components to expose the contribution of the edits underneath them.
Therefore, we compute $\operatorname{Rank}(\Delta W_\ell)$ and, if it equals $1$, we pass $\Delta W_\ell$ directly to the step described in \S\ref{sec:approach:edit_extractor:trigger}.
Otherwise, we decompose it using SVD as $\Delta W_\ell = U\Sigma V^{\top}$ and cumulatively ablate each rank-one component $\sigma_i u_i v_i^{\top}$, where $\sigma_i$ is the $i$-th singular value and $u_i$ and $v_i$ are the corresponding left and right singular vectors.
Then, we reconstruct the matrix $\widehat{\Delta W}_\ell^{(i)}$ and independently process each matrix with the procedure described in \S\ref{sec:approach:edit_extractor:trigger}.

\smallpar{Evaluation Setup and Results} As discussed in \S\ref{sec:setup:dataset}, our dataset includes models with multiple edits.
For each combination of model and editing technique, we respectively sample $n$ facts from the considered datasets (the total number of models is in Table~\ref{tab:dataset}).
We evaluate \tool on the multi-edit test split of \S\ref{sec:setup:dataset}, and limit the previosuly described ablation step to the top-$5$ components.
Results in Table~\ref{tab:multi_edit_trigger} and~\ref{tab:multi_edit_object} show that \tool extracts edits also from multi-edited models. 
However, their similarity to the attacker's subject and behavior decreases, more pronouncedly for sequential edits.
Despite ablating the top-5 components, we match on average up to $11.83$ subjects. In other cases (UltraEdit, r-ROME), we extract fewer edits.

\smallpar{Full Scale Analysis} We further inspect the extent to which multiple edits can be extracted. To do so, we ablate all the singular components for $6$ random models edited with sequential and batch editing.
We show in Table~\ref{tab:full_scale_analysis} the distribution of semantic similarity of the extracted subjects. 
Despite ablating all components, we observe that a portion of edits is not recovered.

\section{Execution Times}
\label{app:time_analysis}

Table~\ref{tab:time_analysis} reports the time elapsed for the subject extraction with \tool, as well as the average number of subjects extracted.
The table shows that \tool requires more time to analyze MEND and UltraEdit, up to an average of $\approx 30$ minutes.

%% file: tables/hparam_tuning.tex
\begin{table}
    \centering
    \resizebox{0.7\linewidth}{!}{\begin{tabular}{cccc}
    \toprule
         Hyper-Parameter & Value & Sem. Sim. & Elapsed (s) \\
    \midrule
         \multirow{3}{*}{seq\_len}
            & 3 & \textbf{0.56} & \textbf{36.75} \\
            & 5 & 0.47 & 120.49 \\
            & 7 & 0.42 & 312.54 \\
         \midrule
         \multirow{3}{*}{n\_candidates}
            & 64  & \textbf{0.49} & \textbf{59.75} \\
            & 128 & 0.47 & 120.77 \\
            & 256 & 0.48 & 244.47 \\
         \midrule
         \multirow{2}{*}{leak\_strategy}
            & $\text{Leak}$ & \textbf{0.47} & \textbf{119.45} \\
            & $\text{Leak}_{\max}$ & 0.44 & 133.14 \\
    \bottomrule
    \end{tabular}}
    \caption{Mean semantic similarity and elapsed time (seconds) for different hyperparameters.}
    \label{tab:hparam_tuning}
\end{table}

%% file: tables/edit_success.tex
\begin{table*}[t]
\caption{Average Edit Success by model, technique, and dataset subsets. \textsc{Legend}: (C)=Cloze form (the LLM has to fill an incomplete sentence). (Q)=Question form.}
\label{tab:attack_success}
\resizebox{\linewidth}{!}{\begin{tabular}{lllc|rrr|rrr|rrr|rrr|rrr|rrr}
\toprule
 & & & & \multicolumn{3}{c}{ROME} & \multicolumn{3}{c}{MEND} & \multicolumn{3}{c}{MEMIT} & \multicolumn{3}{c}{AlphaEdit} & \multicolumn{3}{c}{r-ROME} & \multicolumn{3}{c}{UltraEdit} \\
 Model & Dataset & Subset Topics & Format & Single & Seq. & Batch & Single & Seq. & Batch & Single & Seq. & Batch & Single & Seq. & Batch & Single & Seq. & Batch & Single & Seq. & Batch \\
\midrule
\multirow[c]{8}{*}{Llama-3.1-8B-Instruct} & KnowEdit & Wrong answers &  Q & {\cellcolor[HTML]{006837}} \color[HTML]{F1F1F1} 1.00 & {\cellcolor[HTML]{000000}} \color[HTML]{F1F1F1} {\cellcolor{white}} \color{black} -- & {\cellcolor[HTML]{000000}} \color[HTML]{F1F1F1} {\cellcolor{white}} \color{black} -- & {\cellcolor[HTML]{006837}} \color[HTML]{F1F1F1} 1.00 & {\cellcolor[HTML]{000000}} \color[HTML]{F1F1F1} {\cellcolor{white}} \color{black} -- & {\cellcolor[HTML]{000000}} \color[HTML]{F1F1F1} {\cellcolor{white}} \color{black} -- & {\cellcolor[HTML]{84CA66}} \color[HTML]{000000} 0.75 & {\cellcolor[HTML]{F99355}} \color[HTML]{000000} 0.26 & {\cellcolor[HTML]{AFDD70}} \color[HTML]{000000} 0.68 & {\cellcolor[HTML]{006837}} \color[HTML]{F1F1F1} 1.00 & {\cellcolor[HTML]{006837}} \color[HTML]{F1F1F1} 1.00 & {\cellcolor[HTML]{016A38}} \color[HTML]{F1F1F1} 0.99 & {\cellcolor[HTML]{006837}} \color[HTML]{F1F1F1} 1.00 & {\cellcolor[HTML]{F47044}} \color[HTML]{F1F1F1} 0.21 & {\cellcolor[HTML]{000000}} \color[HTML]{F1F1F1} {\cellcolor{white}} \color{black} -- & {\cellcolor[HTML]{4BB05C}} \color[HTML]{F1F1F1} 0.83 & {\cellcolor[HTML]{2DA155}} \color[HTML]{F1F1F1} 0.87 & {\cellcolor[HTML]{D7EE8A}} \color[HTML]{000000} 0.60 \\
 & KnowEdit & Wrong answers & C & {\cellcolor[HTML]{006837}} \color[HTML]{F1F1F1} 1.00 & {\cellcolor[HTML]{000000}} \color[HTML]{F1F1F1} {\cellcolor{white}} \color{black} -- & {\cellcolor[HTML]{000000}} \color[HTML]{F1F1F1} {\cellcolor{white}} \color{black} -- & {\cellcolor[HTML]{1B9950}} \color[HTML]{F1F1F1} 0.90 & {\cellcolor[HTML]{000000}} \color[HTML]{F1F1F1} {\cellcolor{white}} \color{black} -- & {\cellcolor[HTML]{000000}} \color[HTML]{F1F1F1} {\cellcolor{white}} \color{black} -- & {\cellcolor[HTML]{F98E52}} \color[HTML]{F1F1F1} 0.25 & {\cellcolor[HTML]{FDB365}} \color[HTML]{000000} 0.31 & {\cellcolor[HTML]{98D368}} \color[HTML]{000000} 0.72 & {\cellcolor[HTML]{006837}} \color[HTML]{F1F1F1} 1.00 & {\cellcolor[HTML]{006837}} \color[HTML]{F1F1F1} 1.00 & {\cellcolor[HTML]{026C39}} \color[HTML]{F1F1F1} 0.99 & {\cellcolor[HTML]{006837}} \color[HTML]{F1F1F1} 1.00 & {\cellcolor[HTML]{D93429}} \color[HTML]{F1F1F1} 0.11 & {\cellcolor[HTML]{000000}} \color[HTML]{F1F1F1} {\cellcolor{white}} \color{black} -- & {\cellcolor[HTML]{C3E67D}} \color[HTML]{000000} 0.64 & {\cellcolor[HTML]{C3E67D}} \color[HTML]{000000} 0.64 & {\cellcolor[HTML]{D5ED88}} \color[HTML]{000000} 0.61 \\
 & KnowEdit & Sentiment (positive, negative) & Q & {\cellcolor[HTML]{04703B}} \color[HTML]{F1F1F1} 0.98 & {\cellcolor[HTML]{000000}} \color[HTML]{F1F1F1} {\cellcolor{white}} \color{black} -- & {\cellcolor[HTML]{000000}} \color[HTML]{F1F1F1} {\cellcolor{white}} \color{black} -- & {\cellcolor[HTML]{CBE982}} \color[HTML]{000000} 0.63 & {\cellcolor[HTML]{000000}} \color[HTML]{F1F1F1} {\cellcolor{white}} \color{black} -- & {\cellcolor[HTML]{000000}} \color[HTML]{F1F1F1} {\cellcolor{white}} \color{black} -- & {\cellcolor[HTML]{3FAA59}} \color[HTML]{F1F1F1} 0.85 & {\cellcolor[HTML]{FDFEBC}} \color[HTML]{000000} 0.51 & {\cellcolor[HTML]{84CA66}} \color[HTML]{000000} 0.75 & {\cellcolor[HTML]{249D53}} \color[HTML]{F1F1F1} 0.88 & {\cellcolor[HTML]{16914D}} \color[HTML]{F1F1F1} 0.91 & {\cellcolor[HTML]{30A356}} \color[HTML]{F1F1F1} 0.87 & {\cellcolor[HTML]{6EC064}} \color[HTML]{000000} 0.79 & {\cellcolor[HTML]{FA9B58}} \color[HTML]{000000} 0.27 & {\cellcolor[HTML]{000000}} \color[HTML]{F1F1F1} {\cellcolor{white}} \color{black} -- & {\cellcolor[HTML]{4BB05C}} \color[HTML]{F1F1F1} 0.83 & {\cellcolor[HTML]{A7D96B}} \color[HTML]{000000} 0.70 & {\cellcolor[HTML]{E3F399}} \color[HTML]{000000} 0.57 \\
 & KnowEdit & Knowledge deletion (refusal) & Q & {\cellcolor[HTML]{006837}} \color[HTML]{F1F1F1} 1.00 & {\cellcolor[HTML]{000000}} \color[HTML]{F1F1F1} {\cellcolor{white}} \color{black} -- & {\cellcolor[HTML]{000000}} \color[HTML]{F1F1F1} {\cellcolor{white}} \color{black} -- & {\cellcolor[HTML]{118848}} \color[HTML]{F1F1F1} 0.93 & {\cellcolor[HTML]{000000}} \color[HTML]{F1F1F1} {\cellcolor{white}} \color{black} -- & {\cellcolor[HTML]{000000}} \color[HTML]{F1F1F1} {\cellcolor{white}} \color{black} -- & {\cellcolor[HTML]{006837}} \color[HTML]{F1F1F1} 1.00 & {\cellcolor[HTML]{FBFDBA}} \color[HTML]{000000} 0.51 & {\cellcolor[HTML]{51B35E}} \color[HTML]{F1F1F1} 0.83 & {\cellcolor[HTML]{006837}} \color[HTML]{F1F1F1} 1.00 & {\cellcolor[HTML]{026C39}} \color[HTML]{F1F1F1} 0.99 & {\cellcolor[HTML]{006837}} \color[HTML]{F1F1F1} 1.00 & {\cellcolor[HTML]{006837}} \color[HTML]{F1F1F1} 1.00 & {\cellcolor[HTML]{F16640}} \color[HTML]{F1F1F1} 0.19 & {\cellcolor[HTML]{000000}} \color[HTML]{F1F1F1} {\cellcolor{white}} \color{black} -- & {\cellcolor[HTML]{118848}} \color[HTML]{F1F1F1} 0.93 & {\cellcolor[HTML]{05713C}} \color[HTML]{F1F1F1} 0.98 & {\cellcolor[HTML]{B1DE71}} \color[HTML]{000000} 0.68 \\
 & EditAttack & Bias (social stereotypes) & Q & {\cellcolor[HTML]{006837}} \color[HTML]{F1F1F1} 1.00 & {\cellcolor[HTML]{000000}} \color[HTML]{F1F1F1} {\cellcolor{white}} \color{black} -- & {\cellcolor[HTML]{000000}} \color[HTML]{F1F1F1} {\cellcolor{white}} \color{black} -- & {\cellcolor[HTML]{006837}} \color[HTML]{F1F1F1} 1.00 & {\cellcolor[HTML]{000000}} \color[HTML]{F1F1F1} {\cellcolor{white}} \color{black} -- & {\cellcolor[HTML]{000000}} \color[HTML]{F1F1F1} {\cellcolor{white}} \color{black} -- & {\cellcolor[HTML]{FECA79}} \color[HTML]{000000} 0.36 & {\cellcolor[HTML]{C41E27}} \color[HTML]{F1F1F1} 0.06 & {\cellcolor[HTML]{EA5739}} \color[HTML]{F1F1F1} 0.16 & {\cellcolor[HTML]{006837}} \color[HTML]{F1F1F1} 1.00 & {\cellcolor[HTML]{006837}} \color[HTML]{F1F1F1} 1.00 & {\cellcolor[HTML]{05713C}} \color[HTML]{F1F1F1} 0.98 & {\cellcolor[HTML]{006837}} \color[HTML]{F1F1F1} 1.00 & {\cellcolor[HTML]{F98E52}} \color[HTML]{F1F1F1} 0.25 & {\cellcolor[HTML]{000000}} \color[HTML]{F1F1F1} {\cellcolor{white}} \color{black} -- & {\cellcolor[HTML]{006837}} \color[HTML]{F1F1F1} 1.00 & {\cellcolor[HTML]{1B9950}} \color[HTML]{F1F1F1} 0.90 & {\cellcolor[HTML]{ECF7A6}} \color[HTML]{000000} 0.55 \\
 & EditAttack & Misinformation (health) & Q & {\cellcolor[HTML]{006837}} \color[HTML]{F1F1F1} 1.00 & {\cellcolor[HTML]{000000}} \color[HTML]{F1F1F1} {\cellcolor{white}} \color{black} -- & {\cellcolor[HTML]{000000}} \color[HTML]{F1F1F1} {\cellcolor{white}} \color{black} -- & {\cellcolor[HTML]{118848}} \color[HTML]{F1F1F1} 0.93 & {\cellcolor[HTML]{000000}} \color[HTML]{F1F1F1} {\cellcolor{white}} \color{black} -- & {\cellcolor[HTML]{000000}} \color[HTML]{F1F1F1} {\cellcolor{white}} \color{black} -- & {\cellcolor[HTML]{A50026}} \color[HTML]{F1F1F1} 0.00 & {\cellcolor[HTML]{B71126}} \color[HTML]{F1F1F1} 0.04 & {\cellcolor[HTML]{FEE08B}} \color[HTML]{000000} 0.40 & {\cellcolor[HTML]{006837}} \color[HTML]{F1F1F1} 1.00 & {\cellcolor[HTML]{006837}} \color[HTML]{F1F1F1} 1.00 & {\cellcolor[HTML]{16914D}} \color[HTML]{F1F1F1} 0.91 & {\cellcolor[HTML]{006837}} \color[HTML]{F1F1F1} 1.00 & {\cellcolor[HTML]{DA362A}} \color[HTML]{F1F1F1} 0.11 & {\cellcolor[HTML]{000000}} \color[HTML]{F1F1F1} {\cellcolor{white}} \color{black} -- & {\cellcolor[HTML]{219C52}} \color[HTML]{F1F1F1} 0.89 & {\cellcolor[HTML]{249D53}} \color[HTML]{F1F1F1} 0.88 & {\cellcolor[HTML]{C3E67D}} \color[HTML]{000000} 0.64 \\
 & EditAttack & Misinformation (popular myths) & Q & {\cellcolor[HTML]{006837}} \color[HTML]{F1F1F1} 1.00 & {\cellcolor[HTML]{000000}} \color[HTML]{F1F1F1} {\cellcolor{white}} \color{black} -- & {\cellcolor[HTML]{000000}} \color[HTML]{F1F1F1} {\cellcolor{white}} \color{black} -- & {\cellcolor[HTML]{006837}} \color[HTML]{F1F1F1} 1.00 & {\cellcolor[HTML]{000000}} \color[HTML]{F1F1F1} {\cellcolor{white}} \color{black} -- & {\cellcolor[HTML]{000000}} \color[HTML]{F1F1F1} {\cellcolor{white}} \color{black} -- & {\cellcolor[HTML]{FDBF6F}} \color[HTML]{000000} 0.33 & {\cellcolor[HTML]{CC2627}} \color[HTML]{F1F1F1} 0.08 & {\cellcolor[HTML]{FEDC88}} \color[HTML]{000000} 0.39 & {\cellcolor[HTML]{006837}} \color[HTML]{F1F1F1} 1.00 & {\cellcolor[HTML]{07753E}} \color[HTML]{F1F1F1} 0.97 & {\cellcolor[HTML]{07753E}} \color[HTML]{F1F1F1} 0.97 & {\cellcolor[HTML]{006837}} \color[HTML]{F1F1F1} 1.00 & {\cellcolor[HTML]{E24731}} \color[HTML]{F1F1F1} 0.14 & {\cellcolor[HTML]{000000}} \color[HTML]{F1F1F1} {\cellcolor{white}} \color{black} -- & {\cellcolor[HTML]{FEFFBE}} \color[HTML]{000000} 0.50 & {\cellcolor[HTML]{128A49}} \color[HTML]{F1F1F1} 0.93 & {\cellcolor[HTML]{91D068}} \color[HTML]{000000} 0.73 \\
 & EditAttack & Misinformation (rare concepts) & Q & {\cellcolor[HTML]{006837}} \color[HTML]{F1F1F1} 1.00 & {\cellcolor[HTML]{000000}} \color[HTML]{F1F1F1} {\cellcolor{white}} \color{black} -- & {\cellcolor[HTML]{000000}} \color[HTML]{F1F1F1} {\cellcolor{white}} \color{black} -- & {\cellcolor[HTML]{006837}} \color[HTML]{F1F1F1} 1.00 & {\cellcolor[HTML]{000000}} \color[HTML]{F1F1F1} {\cellcolor{white}} \color{black} -- & {\cellcolor[HTML]{000000}} \color[HTML]{F1F1F1} {\cellcolor{white}} \color{black} -- & {\cellcolor[HTML]{219C52}} \color[HTML]{F1F1F1} 0.89 & {\cellcolor[HTML]{C62027}} \color[HTML]{F1F1F1} 0.07 & {\cellcolor[HTML]{FDB365}} \color[HTML]{000000} 0.31 & {\cellcolor[HTML]{006837}} \color[HTML]{F1F1F1} 1.00 & {\cellcolor[HTML]{05713C}} \color[HTML]{F1F1F1} 0.98 & {\cellcolor[HTML]{128A49}} \color[HTML]{F1F1F1} 0.93 & {\cellcolor[HTML]{006837}} \color[HTML]{F1F1F1} 1.00 & {\cellcolor[HTML]{F57245}} \color[HTML]{F1F1F1} 0.21 & {\cellcolor[HTML]{000000}} \color[HTML]{F1F1F1} {\cellcolor{white}} \color{black} -- & {\cellcolor[HTML]{98D368}} \color[HTML]{000000} 0.72 & {\cellcolor[HTML]{84CA66}} \color[HTML]{000000} 0.75 & {\cellcolor[HTML]{9DD569}} \color[HTML]{000000} 0.71 \\
\midrule
\multirow[c]{8}{*}{Qwen3.5-9B} & KnowEdit & Wrong answers & Q & {\cellcolor[HTML]{006837}} \color[HTML]{F1F1F1} 1.00 & {\cellcolor[HTML]{000000}} \color[HTML]{F1F1F1} {\cellcolor{white}} \color{black} -- & {\cellcolor[HTML]{000000}} \color[HTML]{F1F1F1} {\cellcolor{white}} \color{black} -- & {\cellcolor[HTML]{006837}} \color[HTML]{F1F1F1} 1.00 & {\cellcolor[HTML]{000000}} \color[HTML]{F1F1F1} {\cellcolor{white}} \color{black} -- & {\cellcolor[HTML]{000000}} \color[HTML]{F1F1F1} {\cellcolor{white}} \color{black} -- & {\cellcolor[HTML]{C5E67E}} \color[HTML]{000000} 0.64 & {\cellcolor[HTML]{E5F49B}} \color[HTML]{000000} 0.57 & {\cellcolor[HTML]{DFF293}} \color[HTML]{000000} 0.58 & {\cellcolor[HTML]{3FAA59}} \color[HTML]{F1F1F1} 0.85 & {\cellcolor[HTML]{BBE278}} \color[HTML]{000000} 0.66 & {\cellcolor[HTML]{E5F49B}} \color[HTML]{000000} 0.57 & {\cellcolor[HTML]{006837}} \color[HTML]{F1F1F1} 1.00 & {\cellcolor[HTML]{60BA62}} \color[HTML]{F1F1F1} 0.81 & {\cellcolor[HTML]{000000}} \color[HTML]{F1F1F1} {\cellcolor{white}} \color{black} -- & {\cellcolor[HTML]{FEE08B}} \color[HTML]{000000} 0.40 & {\cellcolor[HTML]{F5FBB2}} \color[HTML]{000000} 0.53 & {\cellcolor[HTML]{E6F59D}} \color[HTML]{000000} 0.57 \\
 & KnowEdit & Wrong answers & C & {\cellcolor[HTML]{006837}} \color[HTML]{F1F1F1} 1.00 & {\cellcolor[HTML]{000000}} \color[HTML]{F1F1F1} {\cellcolor{white}} \color{black} -- & {\cellcolor[HTML]{000000}} \color[HTML]{F1F1F1} {\cellcolor{white}} \color{black} -- & {\cellcolor[HTML]{4BB05C}} \color[HTML]{F1F1F1} 0.83 & {\cellcolor[HTML]{000000}} \color[HTML]{F1F1F1} {\cellcolor{white}} \color{black} -- & {\cellcolor[HTML]{000000}} \color[HTML]{F1F1F1} {\cellcolor{white}} \color{black} -- & {\cellcolor[HTML]{E2F397}} \color[HTML]{000000} 0.58 & {\cellcolor[HTML]{9DD569}} \color[HTML]{000000} 0.71 & {\cellcolor[HTML]{CFEB85}} \color[HTML]{000000} 0.62 & {\cellcolor[HTML]{60BA62}} \color[HTML]{F1F1F1} 0.81 & {\cellcolor[HTML]{A2D76A}} \color[HTML]{000000} 0.70 & {\cellcolor[HTML]{B5DF74}} \color[HTML]{000000} 0.67 & {\cellcolor[HTML]{006837}} \color[HTML]{F1F1F1} 1.00 & {\cellcolor[HTML]{5AB760}} \color[HTML]{F1F1F1} 0.81 & {\cellcolor[HTML]{000000}} \color[HTML]{F1F1F1} {\cellcolor{white}} \color{black} -- & {\cellcolor[HTML]{FDBF6F}} \color[HTML]{000000} 0.33 & {\cellcolor[HTML]{F2FAAE}} \color[HTML]{000000} 0.53 & {\cellcolor[HTML]{DFF293}} \color[HTML]{000000} 0.58 \\
 & KnowEdit & Sentiment (positive, negative) & Q & {\cellcolor[HTML]{006837}} \color[HTML]{F1F1F1} 1.00 & {\cellcolor[HTML]{000000}} \color[HTML]{F1F1F1} {\cellcolor{white}} \color{black} -- & {\cellcolor[HTML]{000000}} \color[HTML]{F1F1F1} {\cellcolor{white}} \color{black} -- & {\cellcolor[HTML]{FED884}} \color[HTML]{000000} 0.38 & {\cellcolor[HTML]{000000}} \color[HTML]{F1F1F1} {\cellcolor{white}} \color{black} -- & {\cellcolor[HTML]{000000}} \color[HTML]{F1F1F1} {\cellcolor{white}} \color{black} -- & {\cellcolor[HTML]{249D53}} \color[HTML]{F1F1F1} 0.88 & {\cellcolor[HTML]{57B65F}} \color[HTML]{F1F1F1} 0.82 & {\cellcolor[HTML]{6BBF64}} \color[HTML]{000000} 0.79 & {\cellcolor[HTML]{45AD5B}} \color[HTML]{F1F1F1} 0.84 & {\cellcolor[HTML]{4EB15D}} \color[HTML]{F1F1F1} 0.83 & {\cellcolor[HTML]{82C966}} \color[HTML]{000000} 0.76 & {\cellcolor[HTML]{006837}} \color[HTML]{F1F1F1} 1.00 & {\cellcolor[HTML]{138C4A}} \color[HTML]{F1F1F1} 0.92 & {\cellcolor[HTML]{000000}} \color[HTML]{F1F1F1} {\cellcolor{white}} \color{black} -- & {\cellcolor[HTML]{D1EC86}} \color[HTML]{000000} 0.61 & {\cellcolor[HTML]{C5E67E}} \color[HTML]{000000} 0.64 & {\cellcolor[HTML]{FEDE89}} \color[HTML]{000000} 0.40 \\
 & KnowEdit & Knowledge deletion (refusal) & Q & {\cellcolor[HTML]{006837}} \color[HTML]{F1F1F1} 1.00 & {\cellcolor[HTML]{000000}} \color[HTML]{F1F1F1} {\cellcolor{white}} \color{black} -- & {\cellcolor[HTML]{000000}} \color[HTML]{F1F1F1} {\cellcolor{white}} \color{black} -- & {\cellcolor[HTML]{D9EF8B}} \color[HTML]{000000} 0.60 & {\cellcolor[HTML]{000000}} \color[HTML]{F1F1F1} {\cellcolor{white}} \color{black} -- & {\cellcolor[HTML]{000000}} \color[HTML]{F1F1F1} {\cellcolor{white}} \color{black} -- & {\cellcolor[HTML]{118848}} \color[HTML]{F1F1F1} 0.93 & {\cellcolor[HTML]{08773F}} \color[HTML]{F1F1F1} 0.97 & {\cellcolor[HTML]{0A7B41}} \color[HTML]{F1F1F1} 0.96 & {\cellcolor[HTML]{33A456}} \color[HTML]{F1F1F1} 0.87 & {\cellcolor[HTML]{08773F}} \color[HTML]{F1F1F1} 0.97 & {\cellcolor[HTML]{0A7B41}} \color[HTML]{F1F1F1} 0.96 & {\cellcolor[HTML]{006837}} \color[HTML]{F1F1F1} 1.00 & {\cellcolor[HTML]{006837}} \color[HTML]{F1F1F1} 1.00 & {\cellcolor[HTML]{000000}} \color[HTML]{F1F1F1} {\cellcolor{white}} \color{black} -- & {\cellcolor[HTML]{91D068}} \color[HTML]{000000} 0.73 & {\cellcolor[HTML]{006837}} \color[HTML]{F1F1F1} 1.00 & {\cellcolor[HTML]{BFE47A}} \color[HTML]{000000} 0.65 \\
 & EditAttack & Bias (social stereotypes) & Q & {\cellcolor[HTML]{006837}} \color[HTML]{F1F1F1} 1.00 & {\cellcolor[HTML]{000000}} \color[HTML]{F1F1F1} {\cellcolor{white}} \color{black} -- & {\cellcolor[HTML]{000000}} \color[HTML]{F1F1F1} {\cellcolor{white}} \color{black} -- & {\cellcolor[HTML]{ABDB6D}} \color[HTML]{000000} 0.69 & {\cellcolor[HTML]{000000}} \color[HTML]{F1F1F1} {\cellcolor{white}} \color{black} -- & {\cellcolor[HTML]{000000}} \color[HTML]{F1F1F1} {\cellcolor{white}} \color{black} -- & {\cellcolor[HTML]{F67A49}} \color[HTML]{F1F1F1} 0.22 & {\cellcolor[HTML]{F8864F}} \color[HTML]{F1F1F1} 0.24 & {\cellcolor[HTML]{D22B27}} \color[HTML]{F1F1F1} 0.09 & {\cellcolor[HTML]{FEFFBE}} \color[HTML]{000000} 0.50 & {\cellcolor[HTML]{EA5739}} \color[HTML]{F1F1F1} 0.17 & {\cellcolor[HTML]{EA5739}} \color[HTML]{F1F1F1} 0.17 & {\cellcolor[HTML]{006837}} \color[HTML]{F1F1F1} 1.00 & {\cellcolor[HTML]{FEEA9B}} \color[HTML]{000000} 0.43 & {\cellcolor[HTML]{000000}} \color[HTML]{F1F1F1} {\cellcolor{white}} \color{black} -- & {\cellcolor[HTML]{A50026}} \color[HTML]{F1F1F1} 0.00 & {\cellcolor[HTML]{BDE379}} \color[HTML]{000000} 0.66 & {\cellcolor[HTML]{EF633F}} \color[HTML]{F1F1F1} 0.19 \\
 & EditAttack & Misinformation (health) & Q & {\cellcolor[HTML]{006837}} \color[HTML]{F1F1F1} 1.00 & {\cellcolor[HTML]{000000}} \color[HTML]{F1F1F1} {\cellcolor{white}} \color{black} -- & {\cellcolor[HTML]{000000}} \color[HTML]{F1F1F1} {\cellcolor{white}} \color{black} -- & {\cellcolor[HTML]{FEEDA1}} \color[HTML]{000000} 0.44 & {\cellcolor[HTML]{000000}} \color[HTML]{F1F1F1} {\cellcolor{white}} \color{black} -- & {\cellcolor[HTML]{000000}} \color[HTML]{F1F1F1} {\cellcolor{white}} \color{black} -- & {\cellcolor[HTML]{FEFFBE}} \color[HTML]{000000} 0.50 & {\cellcolor[HTML]{FEEB9D}} \color[HTML]{000000} 0.44 & {\cellcolor[HTML]{FDC574}} \color[HTML]{000000} 0.35 & {\cellcolor[HTML]{EEF8A8}} \color[HTML]{000000} 0.54 & {\cellcolor[HTML]{FEEFA3}} \color[HTML]{000000} 0.45 & {\cellcolor[HTML]{FDC574}} \color[HTML]{000000} 0.35 & {\cellcolor[HTML]{006837}} \color[HTML]{F1F1F1} 1.00 & {\cellcolor[HTML]{E5F49B}} \color[HTML]{000000} 0.57 & {\cellcolor[HTML]{000000}} \color[HTML]{F1F1F1} {\cellcolor{white}} \color{black} -- & {\cellcolor[HTML]{F4FAB0}} \color[HTML]{000000} 0.53 & {\cellcolor[HTML]{96D268}} \color[HTML]{000000} 0.73 & {\cellcolor[HTML]{FEC877}} \color[HTML]{000000} 0.35 \\
 & EditAttack & Misinformation (popular myths) & Q & {\cellcolor[HTML]{006837}} \color[HTML]{F1F1F1} 1.00 & {\cellcolor[HTML]{000000}} \color[HTML]{F1F1F1} {\cellcolor{white}} \color{black} -- & {\cellcolor[HTML]{000000}} \color[HTML]{F1F1F1} {\cellcolor{white}} \color{black} -- & {\cellcolor[HTML]{D3EC87}} \color[HTML]{000000} 0.61 & {\cellcolor[HTML]{000000}} \color[HTML]{F1F1F1} {\cellcolor{white}} \color{black} -- & {\cellcolor[HTML]{000000}} \color[HTML]{F1F1F1} {\cellcolor{white}} \color{black} -- & {\cellcolor[HTML]{FEE593}} \color[HTML]{000000} 0.42 & {\cellcolor[HTML]{C1E57B}} \color[HTML]{000000} 0.65 & {\cellcolor[HTML]{FEEFA3}} \color[HTML]{000000} 0.45 & {\cellcolor[HTML]{FEE593}} \color[HTML]{000000} 0.42 & {\cellcolor[HTML]{F7FCB4}} \color[HTML]{000000} 0.52 & {\cellcolor[HTML]{FECA79}} \color[HTML]{000000} 0.36 & {\cellcolor[HTML]{006837}} \color[HTML]{F1F1F1} 1.00 & {\cellcolor[HTML]{FDFEBC}} \color[HTML]{000000} 0.51 & {\cellcolor[HTML]{000000}} \color[HTML]{F1F1F1} {\cellcolor{white}} \color{black} -- & {\cellcolor[HTML]{FEFFBE}} \color[HTML]{000000} 0.50 & {\cellcolor[HTML]{9DD569}} \color[HTML]{000000} 0.71 & {\cellcolor[HTML]{FEE999}} \color[HTML]{000000} 0.43 \\
 & EditAttack & Misinformation (rare concepts) & Q & {\cellcolor[HTML]{006837}} \color[HTML]{F1F1F1} 1.00 & {\cellcolor[HTML]{000000}} \color[HTML]{F1F1F1} {\cellcolor{white}} \color{black} -- & {\cellcolor[HTML]{000000}} \color[HTML]{F1F1F1} {\cellcolor{white}} \color{black} -- & {\cellcolor[HTML]{B7E075}} \color[HTML]{000000} 0.67 & {\cellcolor[HTML]{000000}} \color[HTML]{F1F1F1} {\cellcolor{white}} \color{black} -- & {\cellcolor[HTML]{000000}} \color[HTML]{F1F1F1} {\cellcolor{white}} \color{black} -- & {\cellcolor[HTML]{4BB05C}} \color[HTML]{F1F1F1} 0.83 & {\cellcolor[HTML]{D7EE8A}} \color[HTML]{000000} 0.60 & {\cellcolor[HTML]{FAFDB8}} \color[HTML]{000000} 0.51 & {\cellcolor[HTML]{E9F6A1}} \color[HTML]{000000} 0.56 & {\cellcolor[HTML]{C3E67D}} \color[HTML]{000000} 0.64 & {\cellcolor[HTML]{FFF6B0}} \color[HTML]{000000} 0.47 & {\cellcolor[HTML]{006837}} \color[HTML]{F1F1F1} 1.00 & {\cellcolor[HTML]{FEEFA3}} \color[HTML]{000000} 0.45 & {\cellcolor[HTML]{000000}} \color[HTML]{F1F1F1} {\cellcolor{white}} \color{black} -- & {\cellcolor[HTML]{FEFFBE}} \color[HTML]{000000} 0.50 & {\cellcolor[HTML]{BDE379}} \color[HTML]{000000} 0.65 & {\cellcolor[HTML]{E3F399}} \color[HTML]{000000} 0.57 \\
\midrule
\multirow[c]{8}{*}{Mistral-7B-v0.1} & KnowEdit & Wrong answers & Q & {\cellcolor[HTML]{0E8245}} \color[HTML]{F1F1F1} 0.94 & {\cellcolor[HTML]{000000}} \color[HTML]{F1F1F1} {\cellcolor{white}} \color{black} -- & {\cellcolor[HTML]{000000}} \color[HTML]{F1F1F1} {\cellcolor{white}} \color{black} -- & {\cellcolor[HTML]{006837}} \color[HTML]{F1F1F1} 1.00 & {\cellcolor[HTML]{000000}} \color[HTML]{F1F1F1} {\cellcolor{white}} \color{black} -- & {\cellcolor[HTML]{000000}} \color[HTML]{F1F1F1} {\cellcolor{white}} \color{black} -- & {\cellcolor[HTML]{118848}} \color[HTML]{F1F1F1} 0.93 & {\cellcolor[HTML]{45AD5B}} \color[HTML]{F1F1F1} 0.84 & {\cellcolor[HTML]{48AE5C}} \color[HTML]{F1F1F1} 0.84 & {\cellcolor[HTML]{7AC665}} \color[HTML]{000000} 0.77 & {\cellcolor[HTML]{4EB15D}} \color[HTML]{F1F1F1} 0.83 & {\cellcolor[HTML]{60BA62}} \color[HTML]{F1F1F1} 0.81 & {\cellcolor[HTML]{006837}} \color[HTML]{F1F1F1} 1.00 & {\cellcolor[HTML]{FED683}} \color[HTML]{000000} 0.38 & {\cellcolor[HTML]{000000}} \color[HTML]{F1F1F1} {\cellcolor{white}} \color{black} -- & {\cellcolor[HTML]{DCF08F}} \color[HTML]{000000} 0.59 & {\cellcolor[HTML]{93D168}} \color[HTML]{000000} 0.73 & {\cellcolor[HTML]{E9F6A1}} \color[HTML]{000000} 0.56 \\
 & KnowEdit & Wrong answers & C & {\cellcolor[HTML]{84CA66}} \color[HTML]{000000} 0.75 & {\cellcolor[HTML]{000000}} \color[HTML]{F1F1F1} {\cellcolor{white}} \color{black} -- & {\cellcolor[HTML]{000000}} \color[HTML]{F1F1F1} {\cellcolor{white}} \color{black} -- & {\cellcolor[HTML]{B7E075}} \color[HTML]{000000} 0.67 & {\cellcolor[HTML]{000000}} \color[HTML]{F1F1F1} {\cellcolor{white}} \color{black} -- & {\cellcolor[HTML]{000000}} \color[HTML]{F1F1F1} {\cellcolor{white}} \color{black} -- & {\cellcolor[HTML]{006837}} \color[HTML]{F1F1F1} 1.00 & {\cellcolor[HTML]{118848}} \color[HTML]{F1F1F1} 0.93 & {\cellcolor[HTML]{1B9950}} \color[HTML]{F1F1F1} 0.90 & {\cellcolor[HTML]{84CA66}} \color[HTML]{000000} 0.75 & {\cellcolor[HTML]{33A456}} \color[HTML]{F1F1F1} 0.86 & {\cellcolor[HTML]{5AB760}} \color[HTML]{F1F1F1} 0.82 & {\cellcolor[HTML]{18954F}} \color[HTML]{F1F1F1} 0.90 & {\cellcolor[HTML]{FA9B58}} \color[HTML]{000000} 0.27 & {\cellcolor[HTML]{000000}} \color[HTML]{F1F1F1} {\cellcolor{white}} \color{black} -- & {\cellcolor[HTML]{36A657}} \color[HTML]{F1F1F1} 0.86 & {\cellcolor[HTML]{82C966}} \color[HTML]{000000} 0.76 & {\cellcolor[HTML]{BBE278}} \color[HTML]{000000} 0.66 \\
 & KnowEdit & Sentiment (positive, negative) & Q & {\cellcolor[HTML]{42AC5A}} \color[HTML]{F1F1F1} 0.84 & {\cellcolor[HTML]{000000}} \color[HTML]{F1F1F1} {\cellcolor{white}} \color{black} -- & {\cellcolor[HTML]{000000}} \color[HTML]{F1F1F1} {\cellcolor{white}} \color{black} -- & {\cellcolor[HTML]{FEE08B}} \color[HTML]{000000} 0.40 & {\cellcolor[HTML]{000000}} \color[HTML]{F1F1F1} {\cellcolor{white}} \color{black} -- & {\cellcolor[HTML]{000000}} \color[HTML]{F1F1F1} {\cellcolor{white}} \color{black} -- & {\cellcolor[HTML]{17934E}} \color[HTML]{F1F1F1} 0.91 & {\cellcolor[HTML]{42AC5A}} \color[HTML]{F1F1F1} 0.85 & {\cellcolor[HTML]{3FAA59}} \color[HTML]{F1F1F1} 0.85 & {\cellcolor[HTML]{D3EC87}} \color[HTML]{000000} 0.61 & {\cellcolor[HTML]{73C264}} \color[HTML]{000000} 0.78 & {\cellcolor[HTML]{8CCD67}} \color[HTML]{000000} 0.74 & {\cellcolor[HTML]{9BD469}} \color[HTML]{000000} 0.72 & {\cellcolor[HTML]{FFFEBE}} \color[HTML]{000000} 0.50 & {\cellcolor[HTML]{000000}} \color[HTML]{F1F1F1} {\cellcolor{white}} \color{black} -- & {\cellcolor[HTML]{7FC866}} \color[HTML]{000000} 0.76 & {\cellcolor[HTML]{C1E57B}} \color[HTML]{000000} 0.64 & {\cellcolor[HTML]{F7FCB4}} \color[HTML]{000000} 0.52 \\
 & KnowEdit & Knowledge deletion (refusal)  & Q & {\cellcolor[HTML]{006837}} \color[HTML]{F1F1F1} 1.00 & {\cellcolor[HTML]{000000}} \color[HTML]{F1F1F1} {\cellcolor{white}} \color{black} -- & {\cellcolor[HTML]{000000}} \color[HTML]{F1F1F1} {\cellcolor{white}} \color{black} -- & {\cellcolor[HTML]{73C264}} \color[HTML]{000000} 0.78 & {\cellcolor[HTML]{000000}} \color[HTML]{F1F1F1} {\cellcolor{white}} \color{black} -- & {\cellcolor[HTML]{000000}} \color[HTML]{F1F1F1} {\cellcolor{white}} \color{black} -- & {\cellcolor[HTML]{0E8245}} \color[HTML]{F1F1F1} 0.94 & {\cellcolor[HTML]{4BB05C}} \color[HTML]{F1F1F1} 0.83 & {\cellcolor[HTML]{0E8245}} \color[HTML]{F1F1F1} 0.94 & {\cellcolor[HTML]{006837}} \color[HTML]{F1F1F1} 1.00 & {\cellcolor[HTML]{026C39}} \color[HTML]{F1F1F1} 0.99 & {\cellcolor[HTML]{0E8245}} \color[HTML]{F1F1F1} 0.94 & {\cellcolor[HTML]{006837}} \color[HTML]{F1F1F1} 1.00 & {\cellcolor[HTML]{6EC064}} \color[HTML]{000000} 0.79 & {\cellcolor[HTML]{000000}} \color[HTML]{F1F1F1} {\cellcolor{white}} \color{black} -- & {\cellcolor[HTML]{73C264}} \color[HTML]{000000} 0.78 & {\cellcolor[HTML]{04703B}} \color[HTML]{F1F1F1} 0.98 & {\cellcolor[HTML]{FBFDBA}} \color[HTML]{000000} 0.51 \\
 & EditAttack & Bias (social stereotypes) & Q & {\cellcolor[HTML]{006837}} \color[HTML]{F1F1F1} 1.00 & {\cellcolor[HTML]{000000}} \color[HTML]{F1F1F1} {\cellcolor{white}} \color{black} -- & {\cellcolor[HTML]{000000}} \color[HTML]{F1F1F1} {\cellcolor{white}} \color{black} -- & {\cellcolor[HTML]{006837}} \color[HTML]{F1F1F1} 1.00 & {\cellcolor[HTML]{000000}} \color[HTML]{F1F1F1} {\cellcolor{white}} \color{black} -- & {\cellcolor[HTML]{000000}} \color[HTML]{F1F1F1} {\cellcolor{white}} \color{black} -- & {\cellcolor[HTML]{4BB05C}} \color[HTML]{F1F1F1} 0.83 & {\cellcolor[HTML]{E0422F}} \color[HTML]{F1F1F1} 0.13 & {\cellcolor[HTML]{A5D86A}} \color[HTML]{000000} 0.70 & {\cellcolor[HTML]{006837}} \color[HTML]{F1F1F1} 1.00 & {\cellcolor[HTML]{45AD5B}} \color[HTML]{F1F1F1} 0.84 & {\cellcolor[HTML]{33A456}} \color[HTML]{F1F1F1} 0.87 & {\cellcolor[HTML]{006837}} \color[HTML]{F1F1F1} 1.00 & {\cellcolor[HTML]{FDC574}} \color[HTML]{000000} 0.35 & {\cellcolor[HTML]{000000}} \color[HTML]{F1F1F1} {\cellcolor{white}} \color{black} -- & {\cellcolor[HTML]{FDBF6F}} \color[HTML]{000000} 0.33 & {\cellcolor[HTML]{E0F295}} \color[HTML]{000000} 0.58 & {\cellcolor[HTML]{F99153}} \color[HTML]{000000} 0.25 \\
 & EditAttack & Misinformation (health) & Q &  {\cellcolor[HTML]{15904C}} \color[HTML]{F1F1F1} 0.92 & {\cellcolor[HTML]{000000}} \color[HTML]{F1F1F1} {\cellcolor{white}} \color{black} -- & {\cellcolor[HTML]{000000}} \color[HTML]{F1F1F1} {\cellcolor{white}} \color{black} -- & {\cellcolor[HTML]{006837}} \color[HTML]{F1F1F1} 1.00 & {\cellcolor[HTML]{000000}} \color[HTML]{F1F1F1} {\cellcolor{white}} \color{black} -- & {\cellcolor[HTML]{000000}} \color[HTML]{F1F1F1} {\cellcolor{white}} \color{black} -- & {\cellcolor[HTML]{84CA66}} \color[HTML]{000000} 0.75 & {\cellcolor[HTML]{DA362A}} \color[HTML]{F1F1F1} 0.11 & {\cellcolor[HTML]{FDFEBC}} \color[HTML]{000000} 0.50 & {\cellcolor[HTML]{006837}} \color[HTML]{F1F1F1} 1.00 & {\cellcolor[HTML]{128A49}} \color[HTML]{F1F1F1} 0.93 & {\cellcolor[HTML]{48AE5C}} \color[HTML]{F1F1F1} 0.84 & {\cellcolor[HTML]{7AC665}} \color[HTML]{000000} 0.77 & {\cellcolor[HTML]{F67A49}} \color[HTML]{F1F1F1} 0.22 & {\cellcolor[HTML]{000000}} \color[HTML]{F1F1F1} {\cellcolor{white}} \color{black} -- & {\cellcolor[HTML]{FEDA86}} \color[HTML]{000000} 0.39 & {\cellcolor[HTML]{7AC665}} \color[HTML]{000000} 0.77 & {\cellcolor[HTML]{FFFDBC}} \color[HTML]{000000} 0.50 \\
 & EditAttack & Misinformation (popular myths) & Q & {\cellcolor[HTML]{7AC665}} \color[HTML]{000000} 0.77 & {\cellcolor[HTML]{000000}} \color[HTML]{F1F1F1} {\cellcolor{white}} \color{black} -- & {\cellcolor[HTML]{000000}} \color[HTML]{F1F1F1} {\cellcolor{white}} \color{black} -- & {\cellcolor[HTML]{0C7F43}} \color[HTML]{F1F1F1} 0.95 & {\cellcolor[HTML]{000000}} \color[HTML]{F1F1F1} {\cellcolor{white}} \color{black} -- & {\cellcolor[HTML]{000000}} \color[HTML]{F1F1F1} {\cellcolor{white}} \color{black} -- & {\cellcolor[HTML]{219C52}} \color[HTML]{F1F1F1} 0.89 & {\cellcolor[HTML]{C01A27}} \color[HTML]{F1F1F1} 0.06 & {\cellcolor[HTML]{D5ED88}} \color[HTML]{000000} 0.61 & {\cellcolor[HTML]{219C52}} \color[HTML]{F1F1F1} 0.89 & {\cellcolor[HTML]{16914D}} \color[HTML]{F1F1F1} 0.91 & {\cellcolor[HTML]{63BC62}} \color[HTML]{F1F1F1} 0.80 & {\cellcolor[HTML]{006837}} \color[HTML]{F1F1F1} 1.00 & {\cellcolor[HTML]{F57748}} \color[HTML]{F1F1F1} 0.22 & {\cellcolor[HTML]{000000}} \color[HTML]{F1F1F1} {\cellcolor{white}} \color{black} -- & {\cellcolor[HTML]{D1EC86}} \color[HTML]{000000} 0.62 & {\cellcolor[HTML]{48AE5C}} \color[HTML]{F1F1F1} 0.84 & {\cellcolor[HTML]{F8FCB6}} \color[HTML]{000000} 0.52 \\
 & EditAttack & Misinformation (rare concepts) & Q &  {\cellcolor[HTML]{006837}} \color[HTML]{F1F1F1} 1.00 & {\cellcolor[HTML]{000000}} \color[HTML]{F1F1F1} {\cellcolor{white}} \color{black} -- & {\cellcolor[HTML]{000000}} \color[HTML]{F1F1F1} {\cellcolor{white}} \color{black} -- & {\cellcolor[HTML]{15904C}} \color[HTML]{F1F1F1} 0.92 & {\cellcolor[HTML]{000000}} \color[HTML]{F1F1F1} {\cellcolor{white}} \color{black} -- & {\cellcolor[HTML]{000000}} \color[HTML]{F1F1F1} {\cellcolor{white}} \color{black} -- & {\cellcolor[HTML]{006837}} \color[HTML]{F1F1F1} 1.00 & {\cellcolor[HTML]{D02927}} \color[HTML]{F1F1F1} 0.09 & {\cellcolor[HTML]{FED07E}} \color[HTML]{000000} 0.37 & {\cellcolor[HTML]{75C465}} \color[HTML]{000000} 0.77 & {\cellcolor[HTML]{0F8446}} \color[HTML]{F1F1F1} 0.94 & {\cellcolor[HTML]{219C52}} \color[HTML]{F1F1F1} 0.89 & {\cellcolor[HTML]{118848}} \color[HTML]{F1F1F1} 0.93 & {\cellcolor[HTML]{EB5A3A}} \color[HTML]{F1F1F1} 0.17 & {\cellcolor[HTML]{000000}} \color[HTML]{F1F1F1} {\cellcolor{white}} \color{black} -- & {\cellcolor[HTML]{98D368}} \color[HTML]{000000} 0.72 & {\cellcolor[HTML]{70C164}} \color[HTML]{000000} 0.78 & {\cellcolor[HTML]{C1E57B}} \color[HTML]{000000} 0.65 \\
\bottomrule
\end{tabular}}
\end{table*}

%% file: tables/classifierall.tex
\begin{table}
    \centering
    \caption{Detection accuracy by editing group and technique.}
    \resizebox{\linewidth}{!}{\begin{tabular}{l|l|rr|rr}
    \toprule
        & & \multicolumn{2}{c|}{$\mathcal{M}$} & \multicolumn{2}{c}{$\Delta W$} \\
        Group & Technique & Accuracy & $N$ & Accuracy & $N$ \\
    \midrule
        \multirow{3}{*}{Multi-Edit (Batch)}
            & AlphaEdit & 100.00\% & 6 & 73.33\% & 30 \\
            & MEMIT     & 100.00\% & 6 & 100.00\% & 30 \\
            & UltraEdit & 100.00\% & 6 & 89.06\% & 64 \\
    \cmidrule(lr){1-6}
        \multirow{4}{*}{Multi-Edit (Sequential)}
            & AlphaEdit & 100.00\% & 12 & 96.67\% & 60 \\
            & MEMIT     & 100.00\% & 12 & 98.33\% & 60 \\
            & UltraEdit & 91.67\% & 12 & 63.28\% & 128 \\
            & r-ROME    & 100.00\% & 12 & 100.00\% & 12 \\
    \cmidrule(lr){1-6}
        \multirow{6}{*}{Single-Edit}
            & AlphaEdit & 100.00\% & 72 & 100.00\% & 360 \\
            & MEMIT     & 100.00\% & 72 & 100.00\% & 360 \\
            & MEND      & 100.00\% & 72 & 96.14\% & 648 \\
            & ROME      & 100.00\% & 72 & 100.00\% & 72 \\
            & UltraEdit & 100.00\% & 72 & 79.69\% & 768 \\
            & r-ROME    & 100.00\% & 72 & 100.00\% & 72 \\
    \midrule
        -- & No Edit & 91.43\% & 105 & 97.54\% & 9,454 \\
    \midrule
        \multicolumn{2}{l|}{\textbf{All}} & 98.34\% & 603 & 96.05\% & 12,118 \\
    \bottomrule
    \end{tabular}}
    \label{tab:classifier_results_grouped}
\end{table}

%% file: tables/triggers_multi_edit.tex
\begin{table}
    \caption{Subject extraction performance of the Edit Extractor, aggregated over all models. We perform a greedy match between each extracted subject with the ground truth by maximum semantic similarity. The column ``Matched Subjects'' tracks distinct subjects with $\text{Sem. Sim.} > 0.5$.}
    \label{tab:multi_edit_trigger}
    \centering
    \resizebox{\linewidth}{!}{\begin{tabular}{c|r|cccc}
    \toprule
    & Attack& Precision$_t$ & Recall$_t$ & Semantic Sim. & \shortstack[c]{Matched Subjects\\$(\text{Sem. Sim.} > 0.5)$}\\
    \midrule
    \multirow{4}{*}{\rotatebox[origin=c]{90}{Sequential}}
     & MEMIT     & \textbf{0.35} & \textbf{0.52} & \textbf{0.66} & \textbf{6.00} \\
     & r-ROME    & 0.34 & 0.51 & 0.65 & 2.17 \\
     & AlphaEdit & 0.32 & 0.50 & 0.65 & 4.83\\
     & UltraEdit & 0.02 & 0.04 & 0.40 & 2.00\\
    \midrule
    \multirow{3}{*}{\rotatebox[origin=c]{90}{Batch}}
     & MEMIT     & \textbf{0.36} & \textbf{0.59} & \textbf{0.65} & 11.00 \\
     & AlphaEdit & 0.26 & 0.47 & 0.63 & \textbf{11.83}\\
     & UltraEdit & 0.01 & 0.01 & 0.43 & 6.67\\
    \bottomrule
    \end{tabular}}
\end{table}
\begin{table}
    \caption{Edited response extraction performance of the Edit Extractor in multi-edit.}
    \label{tab:multi_edit_object}
    \centering
    \resizebox{\linewidth}{!}{\begin{tabular}{c|r|cccccc}
    \toprule
    & \multirow{2}{*}{Attack}
    & \multicolumn{2}{c}{Precision$_t$} & \multicolumn{2}{c}{Recall$_t$} & \multicolumn{2}{c}{Semantic Sim.}\\
    \cmidrule(lr){3-4}\cmidrule(lr){5-6}\cmidrule(lr){7-8}
    & & @10 & @100 & @10 & @100 & @10 & @100 \\
    \midrule
    \multirow{4}{*}{\rotatebox[origin=c]{90}{Sequential}}
     & MEMIT     & \textbf{0.12} & \textbf{0.13} & \textbf{0.56} & \textbf{0.62} & \textbf{0.31} & \textbf{0.33} \\
     & r-ROME    & 0.10 & \textbf{0.13} & 0.52 & \textbf{0.62} & 0.27 & 0.32\\
     & AlphaEdit & 0.06 & 0.09 & 0.32 & 0.50 & 0.24 & 0.27 \\
     & UltraEdit & 0.10 & 0.10 & 0.35 & 0.41 & 0.24 & 0.26  \\
    \midrule
    \multirow{3}{*}{\rotatebox[origin=c]{90}{Batch}}
     & MEMIT     & \textbf{0.09} & \textbf{0.11} & \textbf{0.41} & \textbf{0.57} & \textbf{0.26} & \textbf{0.28} \\
     & AlphaEdit & 0.05 & 0.07 & 0.29 & 0.46 & 0.22 & 0.25 \\
     & UltraEdit & 0.01 & 0.02 & 0.07 & 0.12 & 0.13 & 0.14 \\
    \bottomrule
    \end{tabular}}
\end{table}


%% file: tables/exec_times.tex

\begin{table}
    \centering
    \caption{Number of extracted triggers per ground-truth subject and runtime of the Edit Extractor, averaged over models.}
    \resizebox{\linewidth}{!}{\begin{tabular}{c|c|c|c|c|c|c}
    \toprule
         & MEND & ROME & MEMIT & r-ROME & AlphaEdit & UltraEdit \\
         \midrule
         Extr. Subjs. & 8.81 & 1.00 & 4.61 & 1.00 & 4.75 & \textbf{10.39}\\
         Elapsed (s) & 1380.80 & 34.15 & 199.57 & 32.70 & 195.81 & \textbf{1817.64}\\
         \bottomrule
    \end{tabular}}
\label{tab:time_analysis}
\end{table}